# Anionic Au $6p$ honeycomb hosting nodal-line-derived electrons

Takayuki Harada[1,a)], Hiroshi Mizoguchi[1], Takayuki Kikuchi[1], Yuka Hara[2], Akiko Nakamura[3], Hideyuki Yasufuku[3], Toru Hara[2], Motoharu Imai[4,b)], Takayoshi Sasaki[1], and Toshikaze Kariyado[1]

[1]Research Center for Materials Nanoarchitectonics (MANA), National Institute for Materials Science, Tsukuba, Ibaraki 305-0044, Japan.

[2]Research Center for Structural Materials, National Institute for Materials Science, Tsukuba, Ibaraki 305-0047, Japan.

[3]Advanced Engineering and Services Division, National Institute for Materials Science, Tsukuba, Ibaraki 305-0047, Japan.

[4]Research Center for Electronic and Optical Materials, National Institute for Materials Science, Tsukuba, Ibaraki 305-0047, Japan.

[a]Author to whom correspondence should be addressed: HARADA.Takayuki@nims.go.jp

[b]Present address: Department of Physics, Tokyo Metropolitan University, Hachioji, Tokyo 192-0397, Japan

# Abstract

We report the electronic properties of an anionic Au $6p$ honeycomb realized in the layered intermetallic compound $BaAu_2$. X-ray photoemission spectroscopy and first-principles calculations support substantial charge transfer from Ba to Au. The bands near the Fermi level are predominantly derived from Au $6p$ orbitals, in contrast to the $6s$–$6p$-hybridized bands of elemental Au. Calculations without spin–orbit coupling reveal two distinct types of band crossings: a graphene-like Dirac crossing arising from the in-plane honeycomb symmetry and a mirror-protected nodal loop generated by orbital-dependent interlayer coupling. The latter is characterized by a quantized Zak phase of $\pi$ in its projected interior. Including spin–orbit coupling opens a momentum-dependent gap of 15–75 meV along the loop, leaving a nodal-line-derived torus-like Fermi surface. Magnetotransport measurements reveal large nonsaturating magnetoresistance and electron–hole multiband transport consistent with the calculated Fermi surface. These results establish $BaAu_2$ as a chemically stabilized heavy-element $p$-orbital honeycomb and demonstrate charge transfer as a route to nodal-line-derived electrons in anionic noble-metal networks.

A $6p$-orbital honeycomb represents a heavy-element platform of graphene-like $p$-orbital band physics, offering a route to combine the characteristic electronic properties of honeycomb lattices with strong spin–orbit coupling (SOC). In graphene, carbon $p_z$ orbitals form Dirac cones at the K points of the Brillouin zone [1-3]. In heavier main-group analogues, such as silicene, germanene, stanene, and bismuthene, SOC can give rise to massive Dirac dispersions and topological band structures [4-8]. An Au honeycomb provides a particularly intriguing possibility for extending this concept to noble metals. Atomic Au has a nominal $5d^{10}6s^1$ valence configuration, and the bands crossing the Fermi level $E_\mathrm{F}$ in elemental Au are primarily derived from dispersive $6s$–$6p$-hybridized states [9]. Scalar relativistic effects lead to the contraction and energetic stabilization of the Au $6s$ orbital, contributing to its unusually high electronegativity and electron affinity. Under certain chemical conditions, Au can even act as an anion [10].

Low-dimensional Au has recently attracted considerable interest. Theoretical studies have identified a close-packed triangular lattice as the energetically preferred structure of neutral freestanding two-dimensional Au [11], while a less densely packed honeycomb lattice exhibiting a SOC-induced band gap at the K point has also been proposed [12]. Experimentally, single-atom-thick Au layers have been reported [13,14], including goldene with a triangular lattice [14]. Recent calculations have highlighted the dependence of the stability and electronic structure of two-dimensional metals on their lattice geometry and orbital character [15,16]. These considerations motivate the exploration of chemically stabilized Au honeycombs and their characteristic $p$-orbital electronic states.

A possible route to realizing such Au honeycombs is through charge transfer in polar intermetallics and Zintl-related compounds, which enables the formation of atomic networks with bonding and electronic structures distinct from those of their elemental constituents [17]. $BaAu_2$ provides a particularly interesting example, crystallizing in the $AlB_2$-type structure with space group P6/mmm, consisting of Au honeycomb layers separated by triangular Ba layers (Figs. 1(a) and 1(b)) [18-20]. Previous electronic-structure calculations of $BaAu_2$ have addressed charge transfer, chemical bonding, and orbital-dependent interactions within and between the Au layers [20]. Here, we investigate its electronic and transport properties by combining photoemission spectroscopy, magnetotransport measurements, and first-principles calculations. We reveal the “heavy-graphene” band physics of the anionic Au $6p$ honeycomb, characterized by massive Dirac bands, and the emergence of nodal-line-derived electronic states through interlayer coupling. The resulting multiband Fermi surface is consistent with the electron-hole transport observed experimentally, accompanied by large nonsaturating magnetoresistance.

Polycrystalline $BaAu_2$ samples were synthesized by arc melting stoichiometric amounts of Ba and Au under an Ar atmosphere. The formation of the $AlB_2$-type phase was verified by powder x-ray diffraction (Fig. S1). Single-crystalline domains were selected from the polycrystalline ingot, with their crystallographic orientations determined by electron backscatter diffraction (EBSD). Transport samples were fabricated from these domains along selected crystallographic directions using focused-ion-beam microfabrication [21]. Electrical transport measurements were performed with the current applied within the basal plane. First-principles calculations were performed within density-functional theory (DFT), both with and without SOC. Experimental and computational details are provided in the Supplemental Material.

We first examine the chemical and electronic characteristics of the Au honeycomb network. The large difference in Pauling electronegativity between Ba (0.89) and Au (2.4) [22] favors charge transfer from Ba to Au. The in-plane nearest-neighbor Au–Au distance of 2.774 Å in $BaAu_2$ [20] is shorter than that of 2.884 Å in elemental fcc Au [23], despite the lower in-plane coordination number of Au in the honeycomb lattice. Figure 1(c) compares the Au 4f core-level x-ray photoemission spectroscopy (XPS) spectra of $BaAu_2$ and elemental Au. The fitted binding energies, $E_{\mathrm{bin}}$ ($4f_{7/2}$), are 84.13 and 83.92 eV, respectively, corresponding to a positive binding-energy shift of +0.21 eV. The nearly identical Fermi edge positions $E_0$ of the two samples indicate that differential charging is unlikely to account for the observed shift (Fig. S4). Although electron transfer to Au might be expected to decrease the core-level binding energy within a simple electrostatic picture, positive Au $4f$ core-level shifts have previously been observed in compounds of Au with electropositive metals [24,25]. Such shifts involve contributions from both initial-state charge redistribution and final-state screening [25]. To examine this apparently counterintuitive shift, we performed first-principles calculations based on the complete screening picture and the $Z + 1$ approximation [26,27]. As shown in Fig. 1(d), the calculated binding-energy shifts relative to elemental Au are +0.13 eV, which compares well with the experimental value of +0.21 eV in spite of the naïve $Z+1$ approximation. Benchmark calculations for AuZn and AuMg reproduce the positive signs and approximate magnitudes of their larger core-level shifts (Fig. S3 and Table S1). The quantitative agreement between experiment and calculation indicates that the positive core-level shift is compatible with the anionic character of the Au honeycomb in $BaAu_2$. Possible effects of surface degradation on the XPS results are discussed in the Supplemental Material.

Consistent with this interpretation of the XPS results, Bader charge (Löwdin population) analysis [28,29] gives effective atomic charges of $-0.66e$ ($-0.93e$) for Au and $+1.32e$ ($+2.04e$) for Ba. The results indicate substantial charge transfer from Ba to Au, supporting the anionic character of the Au honeycomb network. Note that the Löwdin charge depends on the orbital projection scheme and does not balance since part of electrons go into the interstitial region.

The importance of the chemical environment in maintaining the Au honeycomb network is further suggested by soft-chemical experiments aimed at isolating the Au layers. Treatment of $BaAu_2$ with oxidants like $I_2$ yield a porous, partly flake-like product whose x-ray diffraction pattern is dominated by diffractions of elemental fcc Au, without diffraction evidence establishing the isolation of crystalline Au honeycomb layers (Figs. S7 and S8). This observation suggests an important role of the Ba layers in maintaining the Au honeycomb network.

The calculated band structure reveals the unusual orbital character of the electronic states near $E_F$ in $BaAu_2$. Whereas Au $5d$ orbitals contribute substantially to the occupied valence-band region, the dispersive bands relevant to the characteristic band crossings are predominantly derived from Au $6p$ orbitals [Figs. 2(c) and 2(d)]. This orbital character distinguishes $BaAu_2$ from elemental

Au. The orbital-projected density of states, including the contributions from Au $5d$, $6s$, and $6p$ orbitals and Ba-derived states, is provided in the Figs. S9 and S10.

The planar Au honeycomb geometry allows in-plane $\sigma$-type orbital connectivity involving Au $6s$ and $6p_{x,y}$ orbitals, together with out-of-plane $6p_z$ orbitals [Fig. 2(a)]. The calculated bands along the Γ–K–M–Γ path reveal a marked contrast between these orbital components. Whereas the Au $p_{x,y}$-derived bands include occupied states below $E_\mathrm{F}$, the $p_z$-derived $\pi$ bands forming the graphene-like dispersion lie above $E_\mathrm{F}$ around K-point [shaded region in Fig. 2(d)]. Thus, despite its structural analogy with graphene, the Au honeycomb exhibits a substantially different orbital occupation. Nevertheless, the in-plane symmetry of the honeycomb lattice manifests itself directly in the calculated band structure. When SOC is neglected, the Au $p_z$-derived bands form a graphene-like Dirac crossing at the K point [Fig. 2(e)]. Including SOC opens a gap at this crossing [Fig. 2(f)], producing a massive Dirac dispersion. Although located above $E_\mathrm{F}$, this feature demonstrates the emergence of graphene-like $p$-orbital band physics in an anionic heavy noble-metal network.

A particularly intriguing consequence of stacking the Au honeycomb layers is the emergence of a distinct type of band crossing near $E_\mathrm{F}$. In contrast to the predominantly in-plane dispersion of the Au $p_{x,y}$-derived bands, the Au $p_z$-derived bands exhibit pronounced dispersion along $k_z$ [Figs. 2(c) and 2(d)]. The downward dispersion of the $p_z$-derived band from Γ toward A brings the two types of Au $6p$ bands into contact on the $k_z = \pi/c$ plane where $c$ denotes c-axis length [Fig. 3(a)].

When SOC is neglected in the calculations, the crossing bands have opposite eigenvalues under the mirror operation $M_n$: $(x, y, z) \rightarrow (x, y, -z)$ and therefore cannot hybridize on this plane. Their crossings form a closed nodal loop around the A point. The topological character of the loop is manifested in the $(k_\mathrm{x}, k_\mathrm{y})$ resolved Zak phase with the integration path along $k_\mathrm{z}$. Using the mirror symmetry, the Zak phase is quantized into 0 or $\pi$, and can be captured by the product of mirror eigenvalues (1 or $-1$) of the occupied bands at $k_\mathrm{z} = 0$ and $\pi/c$ [30-32]. As shown in Fig. 3(e), the product is $-1$ (Zak phase $\pi$) inside the projected nodal loop and 1 (Zak phase 0) outside it, identifying a topological distinction between the corresponding one-dimensional momentum-space paths [33,34].

Including SOC lifts the nodal degeneracy [Fig. 3(b)] and introduces a pronounced angular dependence of the gap along the original nodal loop [Fig. 3(c)]. The gap varies between approximately 15 and 75 meV, exhibiting a 60° periodicity reflecting the sixfold rotational symmetry of the crystal. The effect of SOC on the nodal-loop bands is thus strongly momentum dependent, with the maximum gap approximately five times larger than the minimum gap. Remarkably, the geometry of the original nodal loop remains encoded in the Fermi surface calculated with SOC. A torus-like Fermi-surface sheet appears around the A point [Fig. 3(d)], originating from the bands associated with the SOC-gapped nodal loop. Additional three-dimensional electron- and hole-like pockets also cross $E_{\mathrm{F}}$. The electronic structure of $BaAu_2$ is therefore characterized by the coexistence of nodal-line-derived and conventional three-dimensional Fermi-surface sheets.

Figure 4 summarizes the magnetotransport properties of single-crystalline domains of $BaAu_2$ extracted from a polycrystalline sample by focused ion beam (FIB) milling. Air exposure of the specimens was minimized to suppress degradation. Details of sample preparation and handling are provided in the Supplemental Material. The zero-field resistivity decreases with decreasing temperature, indicating metallic behavior, with a residual resistivity ratio of approximately 22 (Fig. S13). At 2 K, the longitudinal resistivity exhibits large, nonsaturating magnetoresistance exceeding 180% at 14 T [Fig. 4(a)]. The Hall resistivity exhibits a clear nonlinear field dependence [Fig. 4(b)], consistent with contributions from multiple types of carriers. The longitudinal and Hall resistivities are described by a two-carrier model, yielding effective electron and hole densities of $n_{\mathrm{e}} = 3.0 \times 10^{21}$ $\mathrm{cm}^{-3}$ and $n_{\mathrm{h}} = 1.7 \times 10^{21}$ $\mathrm{cm}^{-3}$, and mobilities of $\mu_{\mathrm{e}} = 1.2 \times 10^{3}$ $\mathrm{cm}^2\,\mathrm{V}^{-1}\,\mathrm{s}^{-1}$ and $\mu_{\mathrm{h}} = 9.6 \times 10^{2}$ $\mathrm{cm}^2\,\mathrm{V}^{-1}\,\mathrm{s}^{-1}$, respectively, at 2 K. These results indicate the coexistence of electron and hole carriers with comparable effective densities and relatively high mobilities. Given the multiple Fermi-surface sheets, the two-carrier model provides a minimal phenomenological description rather than a unique decomposition of the individual carrier pockets.

The angular dependence of the magnetoresistance provides further insight into the dimensionality of the electronic structure. The longitudinal resistivity is largest for magnetic fields applied along the $c$ axis and decreases monotonically as the field is rotated toward the $a$ axis [Fig. 4(c)]. Nevertheless, substantial magnetoresistance persists for in-plane magnetic fields, indicating that orbital magnetotransport is not restricted to the out-of-plane field component. This behavior is consistent with the three-dimensional character of the calculated Fermi surface.

Figure 4(d) shows a Kohler plot of the magnetoresistance (MR). The magnetoresistance data obtained at different magnetic fields approach a common trend over the overlapping range of $\mu_0 H \rho_0^{-1}$ at higher fields, whereas systematic deviations become apparent at lower fields. The incomplete Kohler scaling suggests the presence of multiple effective scattering scales. Together with the nonlinear Hall response and the moderate anisotropy of the magnetoresistance, these observations support a multiband magnetotransport picture consistent with the calculated Fermi surface.

The electronic structure of $BaAu_2$ illustrates how the characteristic band physics of a honeycomb lattice evolves upon stacking in a heavy-element system. Whereas the in-plane honeycomb symmetry generates graphene-like Dirac bands, orbital-dependent interlayer coupling gives rise to a mirror-protected nodal loop when SOC is neglected. SOC gaps both crossings, producing massive Dirac bands and nodal-line-derived electronic states. The torus-like Fermi surface arising from the crossing of Au $p_z$- and $p_{x,y}$- derived bands is expected to host a momentum-dependent orbital texture. Together with the pronounced angular variation of the SOC-induced gap, this provides an intriguing setting for exploring the interplay between orbital degrees of freedom and SOC in electronic transport. Chemical substitution at the Ba site may enable control over orbital filling and interlayer coupling, while substitution with magnetic elements could introduce exchange interactions into the spin–orbit-coupled electronic structure.

In summary, we have elucidated the characteristic Au $6p$-orbital band physics of the anionic honeycomb metal $BaAu_2$. The in-plane honeycomb symmetry and orbital-dependent interlayer coupling give rise to graphene-like Dirac bands and nodal-line-derived electronic states, respectively, both exhibiting SOC-induced gaps. The resulting torus-like Fermi surface coexists with additional three-dimensional pockets, consistent with the observed large nonsaturating magnetoresistance and electron–hole multiband transport. These findings establish anionic noble-metal honeycombs as a materials platform for exploring the interplay between lattice symmetry, orbital degrees of freedom, and SOC in heavy-element systems.

## Acknowledgement

A part of this work was supported by ARIM of MEXT (No. JPMXP1223NM5155) , Grant-in-Aid for Scientific Research (B) from JSPS (No. 24K01353), and Electron Microscopy Unit in National Institute for Materials Science (NIMS). The calculations in this study have been done using the Numerical Materials Simulator at NIMS, and using the facilities of the Supercomputer Center, the Institute for Solid State Physics, the University of Tokyo.

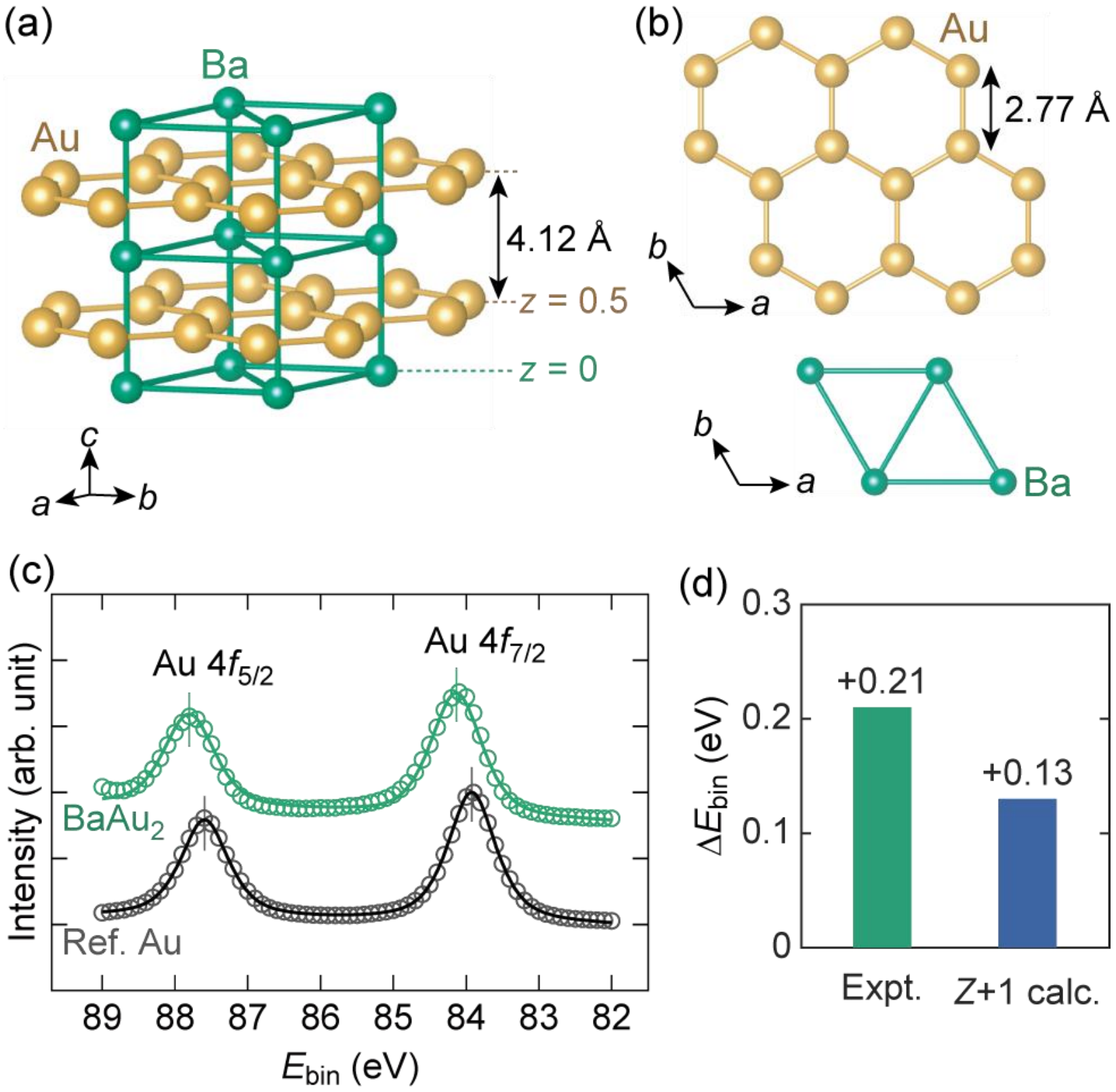

FIG. 1. Crystal structure and Au $4f$ core-level binding-energy shifts of $BaAu_2$. (a) Crystal structure of $BaAu_2$ in the $AlB_2$-type structure [Space group: P6/mmm, $a$ = 4.805(2) Å, $c$ = 4.118(2) Å][20] drawn by VESTA [35]. Ba and Au atoms are shown in green and gold, respectively. (b) Au honeycomb and triangular Ba layers viewed along the $c$ axis. (c) Au $4f$ core-level XPS spectra of $BaAu_2$ (green) and elemental Au (gray). Open circles and solid lines represent experimental data and pseudo-Voigt doublet fits, respectively (see Supplemental Material for fitting details). Vertical lines indicate the fitted peak positions. (d) Experimental and calculated Au $4f$ core-level binding-energy shifts, $\Delta E_{bin}$, relative to elemental Au. The calculations were performed using the $Z + 1$ approximation including spin–orbit coupling (SOC).

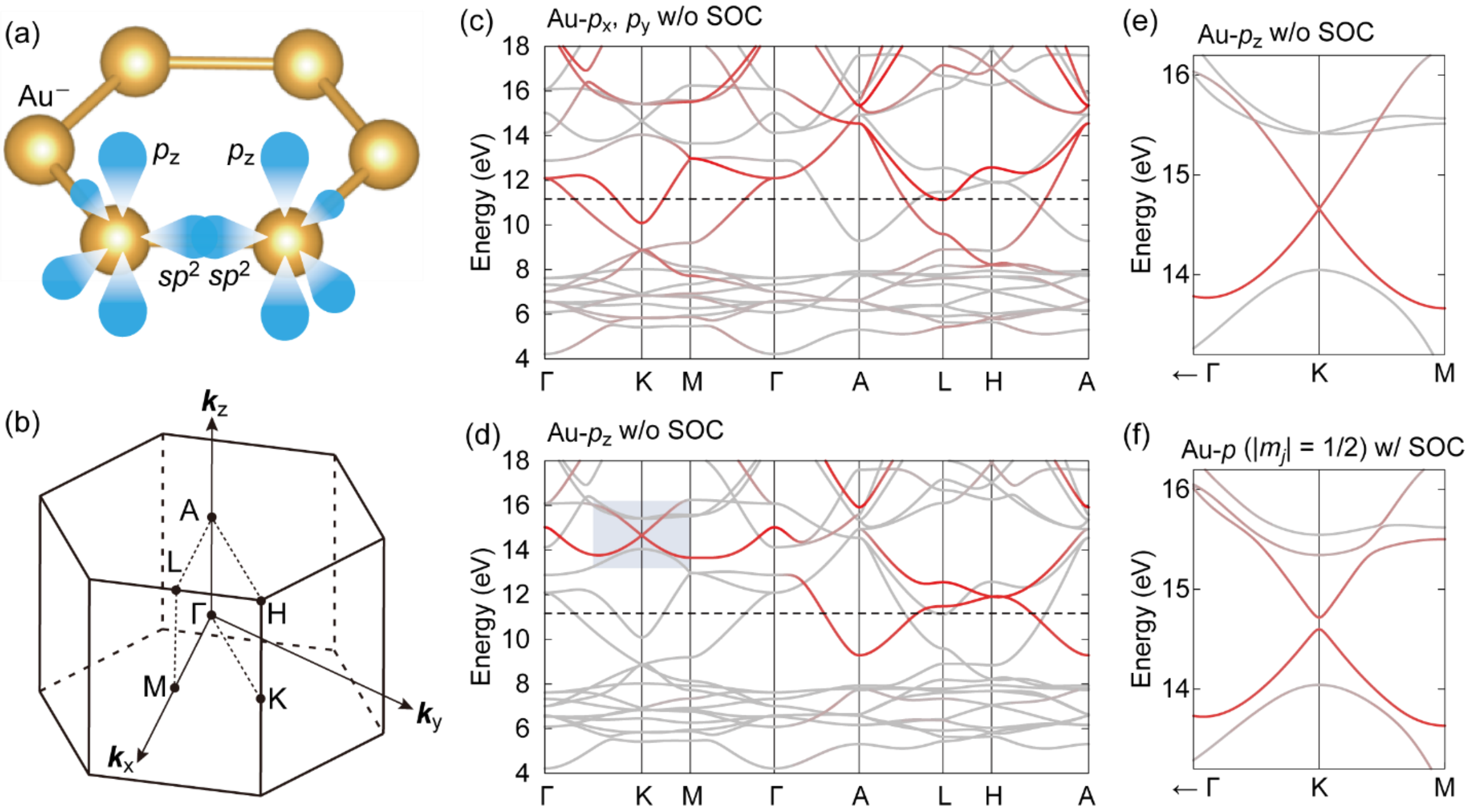

FIG. 2. Orbital-dependent electronic structure and graphene-like band dispersion of $BaAu_2$. (a) Schematic illustration of in-plane $sp^2$-like orbital configurations and out-of-plane $p_z$ orbitals in the Au honeycomb layer. (b) Brillouin zone and high-symmetry points. (c),(d) Orbital-projected band structures calculated without SOC, highlighting the Au $p_{xy}$ and $p_z$ contributions, respectively. The red color intensity represents the corresponding orbital-projected weight. Horizontal dashed lines indicate the Fermi level. (e) Enlarged view of the graphene-like Dirac crossing at the K point, corresponding to the shaded region in (d). (f) Corresponding band structure calculated with SOC, highlighting the Au $p$ contribution with $|m_j| = 1/2$ and showing a massive Dirac dispersion.

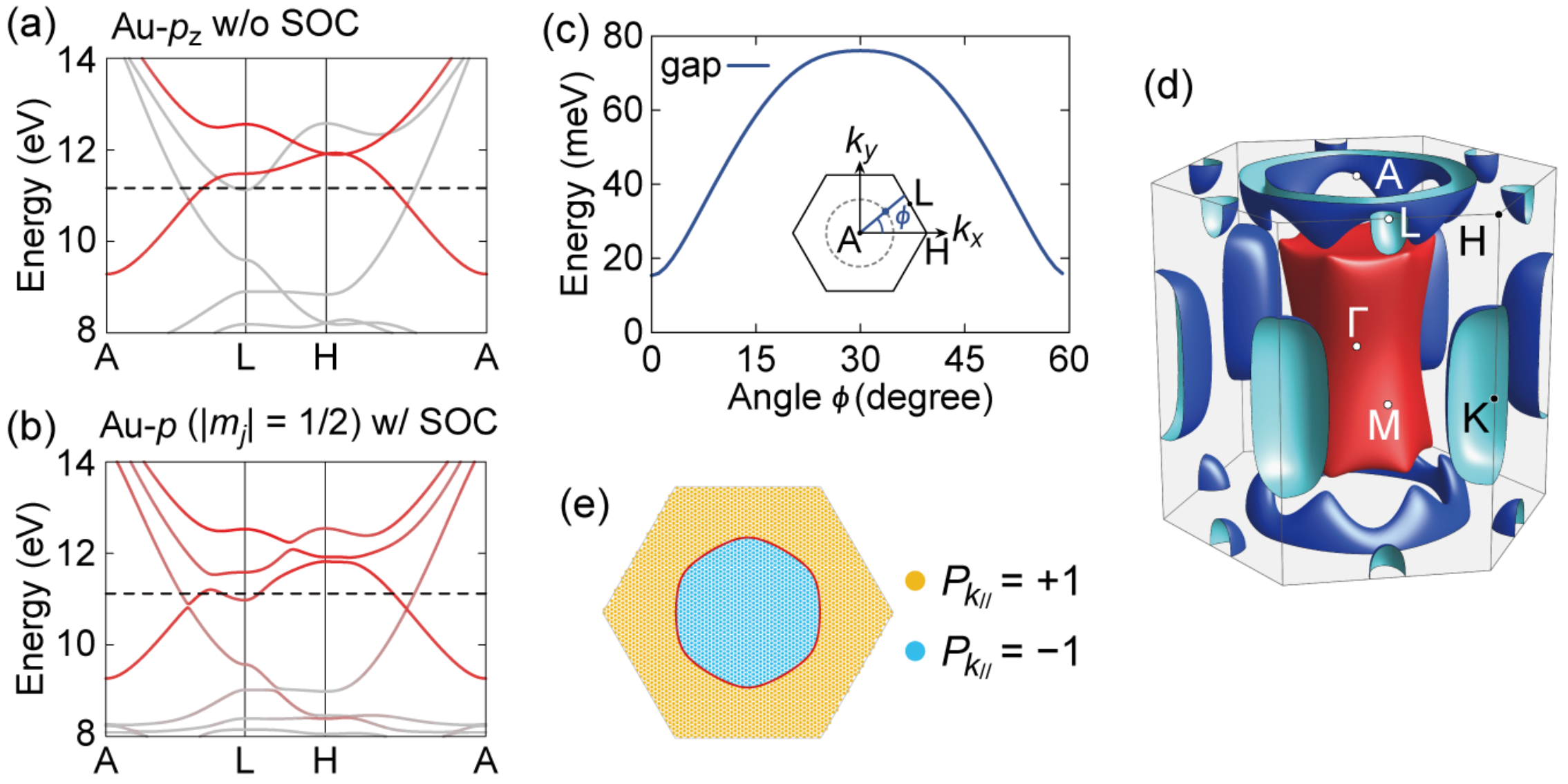

FIG. 3. Nodal-loop-derived electronic structure and Fermi surface of $BaAu_2$. (a) Orbital-projected band structure along the A–L–H–A path calculated without SOC, highlighting the Au $p_z$ contribution. (b) Corresponding band structure calculated with SOC, highlighting the Au $p$ contribution with $|m_j| = 1/2$. Horizontal dashed lines indicate the Fermi level. (c) Azimuthal-angle dependence of the SOC-induced gap along the nodal loop, exhibiting a 60° periodicity. The inset defines the azimuthal angle $\phi$ in the $k_z = 0.5$ plane. (d) Fermi surface calculated with SOC, showing a nodal-line-derived torus-like sheet around the A point together with additional three-dimensional Fermi-surface sheets. The red and blue color correspond to the hole- and electron-like Fermi surfaces, respectively. (e) Momentum-space distribution of the Zak phase calculated along $k_z$ without SOC, represented by $P_{k//} = +1$ and $−1$ for Zak phases of 0 and $\pi$, respectively. The red curve indicates the projected nodal loop.

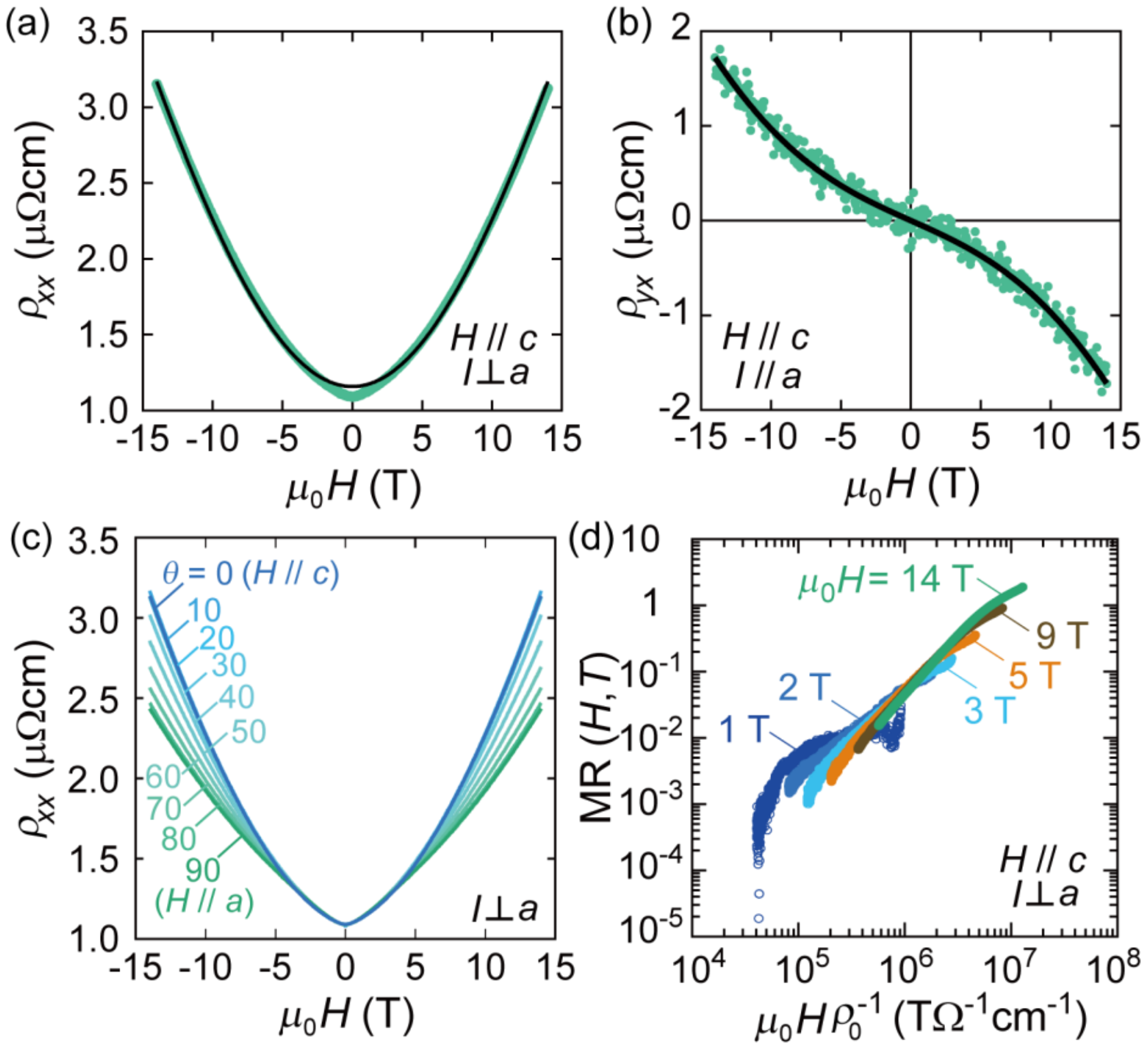

FIG. 4. Magnetotransport properties of $BaAu_2$. (a),(b) Magnetic-field dependence of the longitudinal resistivity $\rho_{xx}$ and Hall resistivity $\rho_{yx}$, respectively, at 2 K. The black curves represent fits to the experimental data using a two-carrier model. (c) Magnetic-field dependence of $\rho_{xx}$ at different field orientations at 2 K. The angle $\theta$ is measured from the $c$ axis toward the $a$ axis. (d) Kohler plot of the magnetoresistance, $\mathrm{MR}(H,T) = [\rho_{xx}(H,T) - \rho_0(T)]/\rho_0(T)$, plotted as a function of $\mu_0 H \rho_0^{-1}$, where $\rho_0(T) = \rho_{xx}(0,T)$. Different colors represent different magnetic fields.

**Reference**

[1] A. H. Castro Neto, F. Guinea, N. M. R. Peres, K. S. Novoselov, and A. K. Geim, Rev. Mod. Phys. **81**, 109 (2009).

[2] P. R. Wallace, Phys. Rev. **71**, 622 (1947).

[3] C. L. Kane and E. J. Mele, Phys. Rev. Lett. **95**, 226801 (2005).

[4] C.-C. Liu, W. Feng, and Y. Yao, Phys. Rev. Lett. **107**, 076802 (2011).

[5] C.-C. Liu, H. Jiang, and Y. Yao, Phys. Rev. B **84**, 195430 (2011).

[6] Y. Xu, B. Yan, H.-J. Zhang, J. Wang, G. Xu, P. Tang, W. Duan, and S.-C. Zhang, Phys. Rev. Lett. **111**, 136804 (2013).

[7] M. E. Dávila, L. Xian, S. Cahangirov, A. Rubio, and G. Le Lay, New J. Phys. **16**, 095002 (2014).

[8] F. Reis, G. Li, L. Dudy, M. Bauernfeind, S. Glass, W. Hanke, R. Thomale, J. Schäfer, and R. Claessen, Science **357**, 287 (2017).

[9] T. Rangel, D. Kecik, P. E. Trevisanutto, G. M. Rignanese, H. Van Swygenhoven, and V. Olevano, Phys. Rev. B **86**, 125125 (2012).

[10] M. Jansen, Chem. Soc. Rev. **37**, 1826 (2008).

[11] L.-M. Yang, M. Dornfeld, T. Frauenheim, and E. Ganz, Phys. Chem. Chem. Phys. **17**, 26036 (2015).

[12] N. Liu, S. Jin, L. Guo, G. Wang, H. Shao, L. Chen, and X. Chen, Phys. Rev. B **95**, 155311 (2017).

[13] S. K. Sharma, R. Pasricha, J. Weston, T. Blanton, and R. Jagannathan, ACS Appl. Mater. Interfaces **14**, 54992 (2022).

[14] S. Kashiwaya, Y. Shi, J. Lu, D. G. Sangiovanni, G. Greczynski, M. Magnuson, M. Andersson, J. Rosen, and L. Hultman, Nat. Synth. **3**, 744 (2024).

[15] K. R. Abidi and P. Koskinen, Nanoscale **16**, 19649 (2024).

[16] K. R. Abidi, M. Bagheri, and P. Koskinen, Phys. Rev. B **113**, 115117 (2026).

[17] H. Schäfer, B. Eisenmann, and W. Müller, Angew. Chem. Int. Ed. **12**, 694 (1973).

[18] G. Bruzzone and F. Merlo, Journal of the Less Common Metals **85**, 285 (1982).

[19] R. Ferro, A. Saccone, D. Macciò, and S. Delfino, Gold Bull. **36**, 39 (2003).

[20] W. F. Harms, Albert-Ludwigs-Universität Freiburg, 2008.

[21] P. J. W. Moll, Annu. Rev. Condens. Matter Phys. **9**, 147 (2018).

[22] W. M. Haynes, D. R. Lide, and T. J. Bruno, *CRC Handbook of Chemistry and Physics 94th Edition* (CRC Press, 2013).

[23] M. E. Straumanis, Monatsh. Chem. **102**, 1377 (1971).

[24] A. F. Carley, M. W. Roberts, and A. K. Santra, J. Phys. Chem. B **101**, 9978 (1997).

[25] G. K. Wertheim, R. L. Cohen, G. Crecelius, K. W. West, and J. H. Wernick, Phys. Rev. B **20**,

860 (1979).

[26] B. Johansson and N. Mårtensson, Phys. Rev. B **21**, 4427 (1980).

[27] N. Mårtensson, R. Nyholm, H. Calén, J. Hedman, and B. Johansson, Phys. Rev. B **24**, 1725 (1981).

[28] G. Henkelman, A. Arnaldsson, and H. Jónsson, Computational Materials Science **36**, 354 (2006).

[29] M. Yu and D. R. Trinkle, The Journal of Chemical Physics **134** (2011).

[30] C. Herring, Phys. Rev. **52**, 365 (1937).

[31] T. L. Hughes, E. Prodan, and B. A. Bernevig, Phys. Rev. B **83**, 245132 (2011).

[32] Y. H. Chan, C.-K. Chiu, M. Y. Chou, and A. P. Schnyder, Phys. Rev. B **93**, 205132 (2016).

[33] J. Zak, Phys. Rev. Lett. **62**, 2747 (1989).

[34] Y. Kim, B. J. Wieder, C. L. Kane, and A. M. Rappe, Phys. Rev. Lett. **115**, 036806 (2015).

[35] K. Momma and F. Izumi, J. Appl. Crystallogr. **44**, 1272 (2011).

**Supplemental Material for**

# Anionic Au 6p honeycomb hosting nodal-line-derived electrons

Takayuki Harada, Hiroshi Mizoguchi, Takayuki Kikuchi, Yuka Hara, Akiko Nakamura, Hideyuki Yasufuku, Toru Hara, Motoharu Imai, Takayoshi Sasaki, and Toshikaze Kariyado

This supplemental material includes:

# 1. Experimental and computational methods

## Sample preparation and structural characterization

Polycrystalline samples of $BaAu_2$ were synthesized by arc melting of Ba (99.99% purity, Sigma Aldrich) and Au (≥99.99% purity, Tanaka Precious Metal Technologies) under an Ar atmosphere. The crystal structure was characterized by powder x-ray diffraction (XRD) using Cu Kα radiation (Malvern Panalytical Empyrean 3). The microstructure and chemical composition were examined by scanning electron microscopy (SEM) and energy-dispersive x-ray spectroscopy (EDX) (Hitachi High-Tech S-4800 / Horiba X-MAX 80).

## X-ray photoelectron spectroscopy

X-ray photoelectron spectroscopy (XPS) measurements were performed using a PHI Quantes (ULVAC-PHI) with monochromatic Al Kα radiation (1486.6 eV). The photoelectron emission angle was 45° relative to the nominal surface normal. The $BaAu_2$ sample was fractured immediately before the measurements and promptly introduced into the vacuum chamber. A metallic Au sample was measured as a reference. The spectra used for the analysis were acquired without charge neutralization. The core-level spectra were fitted using pseudo-Voigt functions with a linear background. The details of the fitting procedures and the effects of surface degradation are described in the following sections.

## Magnetotransport measurements

Single-crystalline domains were extracted from the arc-melted polycrystalline samples by focused ion beam (FIB) milling (Thermo Fischer Scientific, Scios). Their crystallographic orientations were determined by electron backscatter diffraction (EBSD) (Hitach High-Tech SMF-1000) prior to further FIB machining into specimens for magnetotransport measurements. Electrical contacts were prepared by FIB-induced Pt deposition.

Electrical resistivity and Hall resistivity were measured using a Physical Property Measurement System (PPMS DynaCool, Quantum Design) at temperatures down to 2 K and magnetic fields up to 14 T. The angular dependence of the magnetoresistance was measured by rotating the specimens relative to the magnetic field. Precautions taken to minimize air exposure during sample handling are described below.

## First-principles calculations

First-principles calculations based on density functional theory (DFT) were performed using Quantum Espresso package [4,5], where the plane-wave method is implemented. The experimental lattice parameters taken from the reference [6] were used for the calculations. For the exchange-correlation functional, the Perdew-Burke-Ernzerhof type generalized gradient approximation was adapted [7]. The pseudopotentials generated with the projector-augmented-wave method were taken from PSlibrary [8]. The cutoff energies for plane waves and charge density were 45 Ry and 450 Ry, respectively. A reduced $k$-point grid corresponding to a $12 \times 12 \times 12$ ($72 \times 72 \times 72$) regular grid was used in the self-consistent cycles (non-self-consistent calculation for Fermi surface).

The electronic band structures were calculated both with and without spin-orbit coupling (SOC). The orbital character of the electronic states and charge transfer between Ba and Au were examined by orbital-projected band structures, Löwdin population analysis, and Bader charge analysis [7,8], respectively. The Fermi surfaces were plotted using ListInterpolation function in Wolfram Mathematica.

The Au $4f$ core-level binding-energy shifts were evaluated on the basis of the complete screening picture and $Z + 1$ approximation [4,5], in which a completely screened core state of $Z$ atom is approximated by the core state of $Z + 1$ atom (Hg for Au). In the calculation, an Au atom was replaced by Hg atom in a $4 \times 4 \times 4$ supercell for elemental fcc Au and a $3 \times 3 \times 3$ supercell for $BaAu_2$.

## 2. Structural and compositional characterization of $BaAu_2$

We characterized the $BaAu_2$ polycrystalline powders by x-ray diffraction (XRD) as shown in Fig. S1. The measured XRD pattern is well reproduced by the reported peak positions and relative intensities for $BaAu_2$ (ICDD PDF #01-078-7997), confirming the formation of the $AlB_2$-type $BaAu_2$ phase.

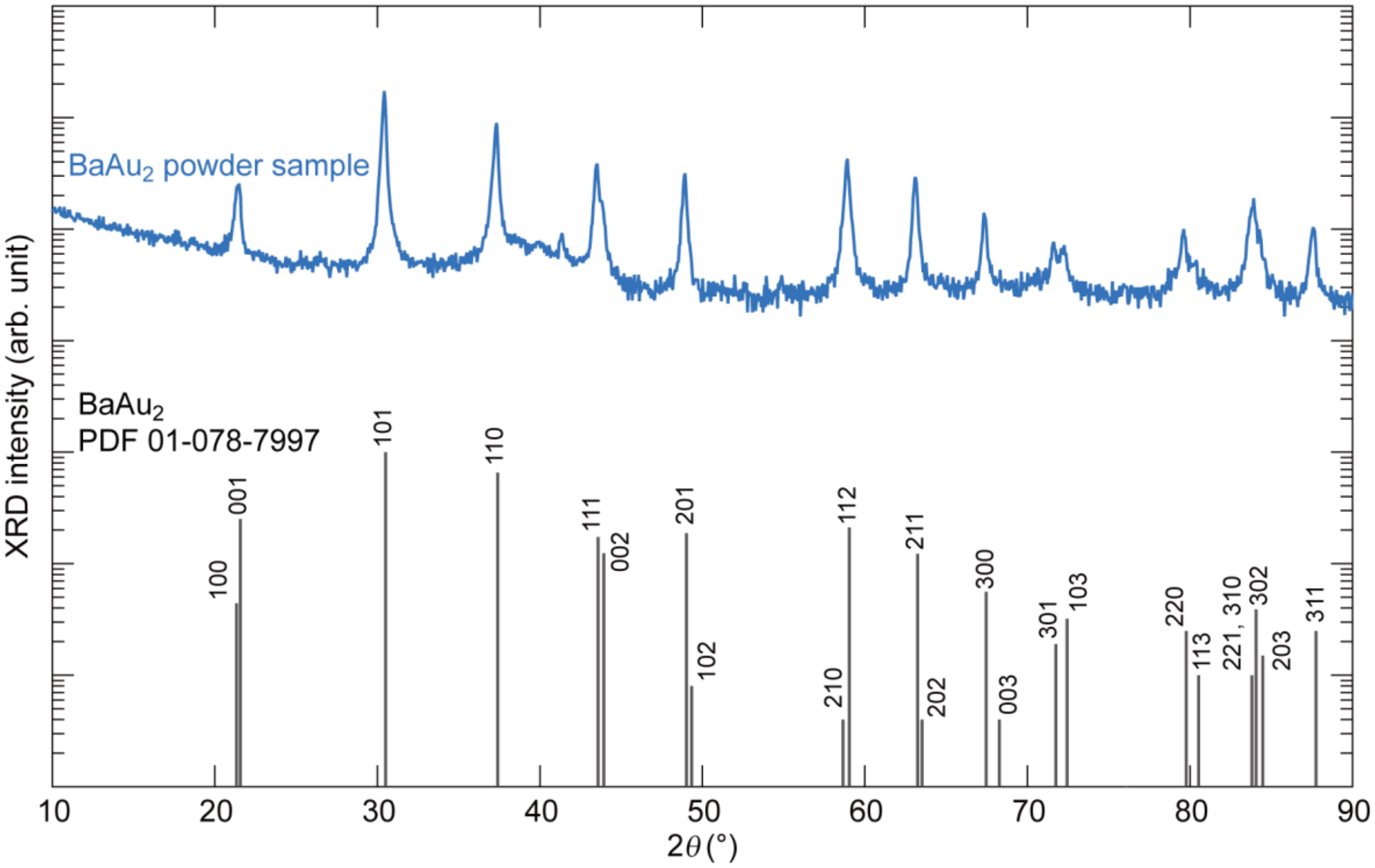

FIG. S1. Powder X-ray diffraction pattern of $BaAu_2$ measured at room temperature using Cu $K\alpha1$ radiation. The blue curve shows the measured pattern, and the vertical bars show the reference peak positions and relative intensities for $BaAu_2$ from ICDD PDF 01-078-7997. The indexed reflection planes are labeled by their Miller indices.

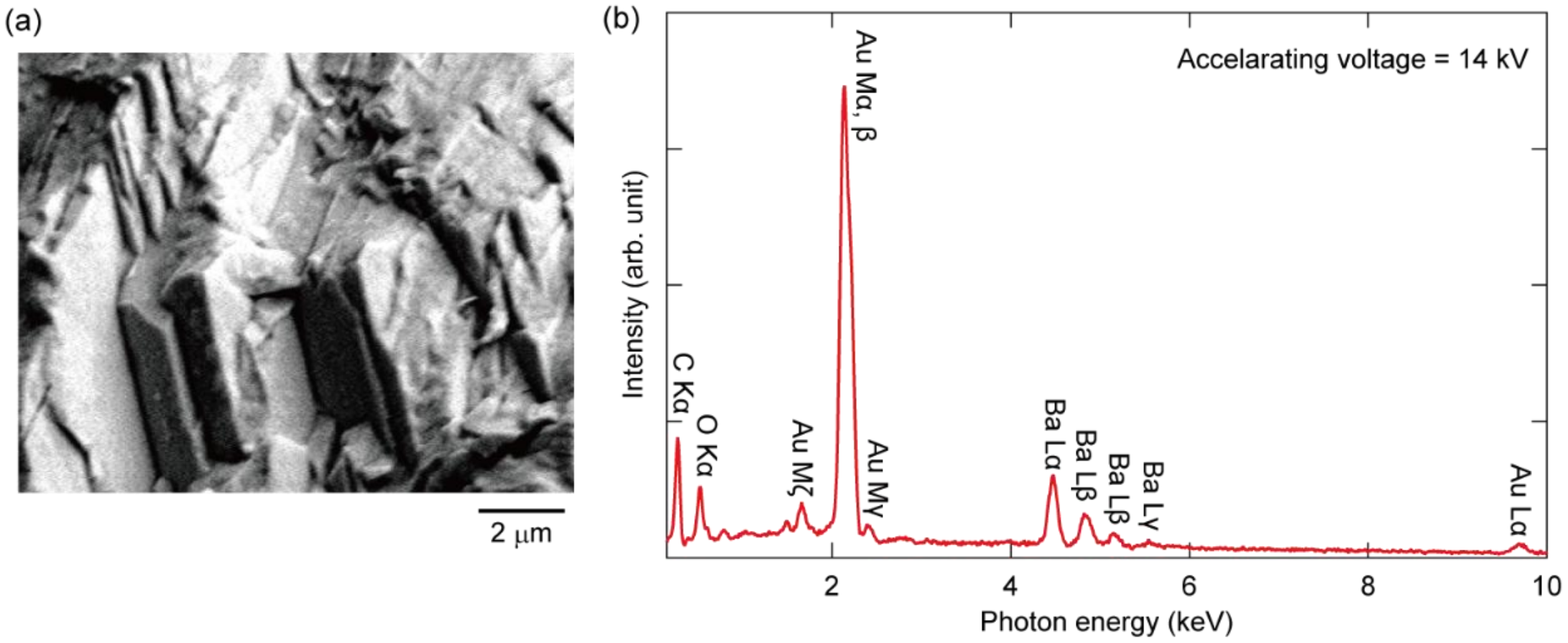

FIG. S2. (a) SEM image of a fracture surface of $BaAu_2$ synthesized by arc-melting, showing well-developed facets. (b) Representative EDX spectrum of $BaAu_2$ with the characteristic x-ray lines indicated.

Figure S2(a) shows an SEM image of a fracture surface of arc-melted $BaAu_2$, revealing well-developed facets. Such faceted regions were selected for the extraction of single-crystalline domains by FIB milling. The crystallographic orientations of the extracted domains were determined by EBSD prior to further FIB machining for magnetotransport measurements. EDX analysis using the Ba L and Au M lines at accelerating voltages of 12–15 kV yields an average Au/Ba atomic ratio of $1.91 \pm 0.14$ (mean ± standard deviation of six measurements), in reasonable agreement with the nominal stoichiometry of $BaAu_2$.

## 3. Fitting of XPS spectra by the pseudo-Voigt function.

The Au $4f$ spectra measured using Al $K\alpha$ radiation were analyzed by fitting the $4f_{7/2}$ and $4f_{5/2}$ spin–orbit components with pseudo-Voigt function and a linear background. The spin–orbit splitting was fixed at 3.67 eV, and the branching ratio ($4f_{7/2} : 4f_{5/2}$) was fixed at 4 : 3. The two components were constrained to have the same full width at half maximum and Gaussian–Lorentzian mixing parameter. The same fitting procedure and binding-energy range (82–89 eV) were used for $BaAu_2$ and the metallic Au reference.

## 4. Calculation of the core-level shifts in $BaAu_2$

The Au 4*f* core-level binding-energy shifts were evaluated using the $Z + 1$ approximation (equivalent-core approximation). As schematically illustrated in Fig. S3, the removal of a core electron reduces the screening of the nuclear charge by one unit. The effective potential experienced by the valence electrons outside the core-hole region can therefore be approximated by that of an atom with atomic number $Z + 1$. In the present case, the core-ionized Au atom is modeled by its neighboring element Hg. Within this approximation, the core-level binding-energy (BE) shift relative to elemental Au is given by

$$\Delta E_{bin} = BE_{target} - BE_{ref} \simeq \left(E_{target}^{Z+1} - E_{target}\right) - \left(E_{ref}^{Z+1} - E_{ref}\right)$$

where $E$ and $E^{Z+1}$ denote the total energies of the original and $Z + 1$ substituted systems, respectively. The atomic contribution $C$ is assumed to be independent of the chemical environment and thus cancels when the binding-energy difference is evaluated.

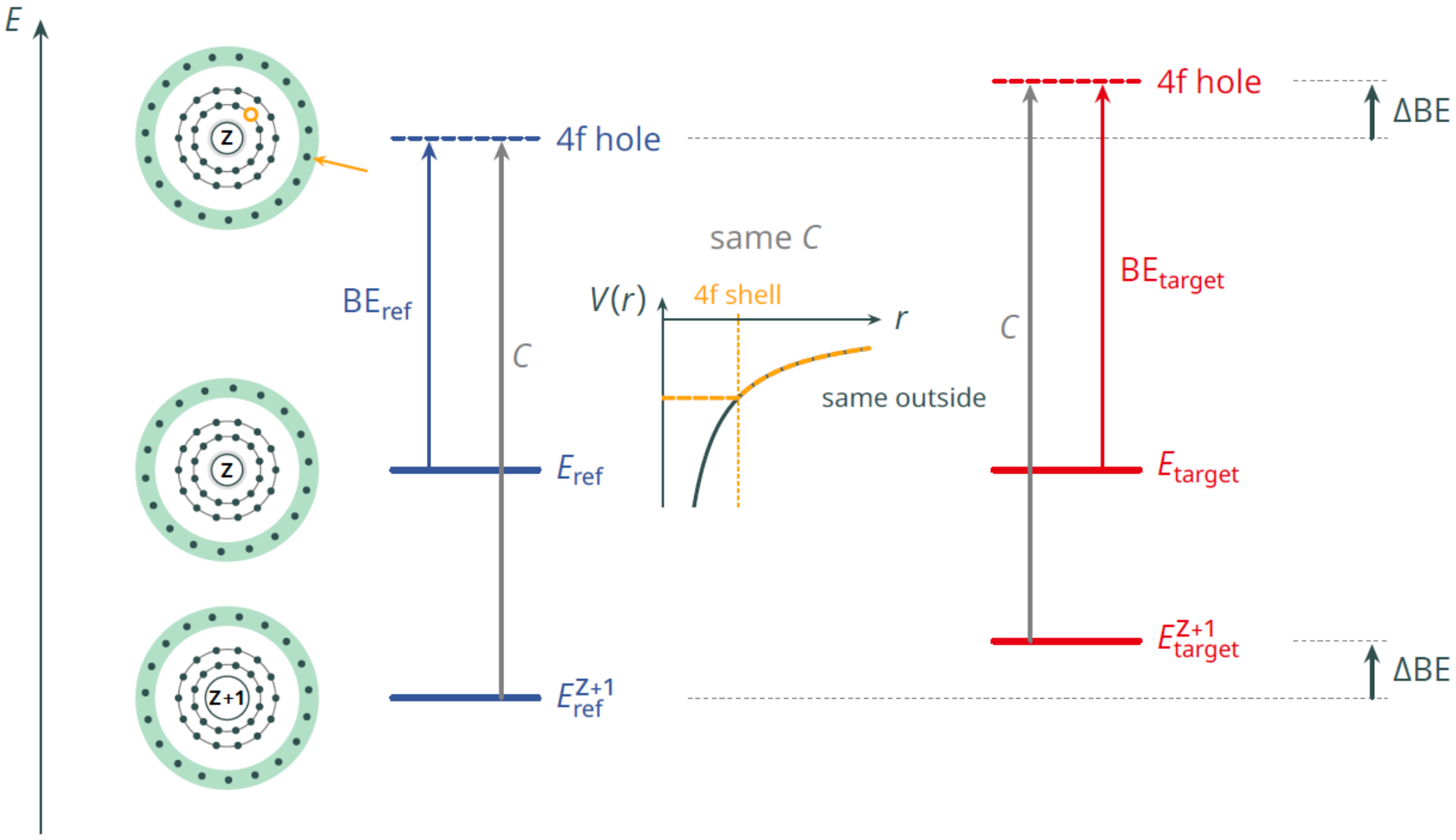

FIG. S3. Schematic illustration of the $Z + 1$ approximation used to calculate core-level binding-energy shifts. The effective potential outside the core-hole region is approximated by that of an atom with atomic number $Z + 1$. The atomic contribution $C$ is assumed to be independent of the chemical environment and cancels in the evaluation of the binding-energy shift between the target and reference systems.

To assess the reliability of the calculated binding-energy shifts, the same approach was applied to AuZn and AuMg, for which experimental values have been reported. As summarized in Table S1, the calculations reproduce the positive binding-energy shifts in both compounds and their approximate magnitudes. For $BaAu_2$, the calculated shifts of +0.13 eV with SOC are in reasonable agreement with the experimental value of +0.21 eV. This agreement indicates that the experimentally observed positive core-level binding-energy shift is consistent with the calculated electronic structure of the anionic Au honeycomb in $BaAu_2$.

TABLE S1. Comparison of the calculated and experimental Au $4f$ core-level binding-energy shifts relative to elemental Au for AuZn [1,2], AuMg [1,3], and $BaAu_2$. All values are given in eV and positive values indicate an increase in binding energy.

| Compound | Structure | $Z$+1 (calculation) | Experiment |
| --- | --- | --- | --- |
| AuZn | B2, $a$ = 3.145 Å [2] | +0.68 | +0.54 [1] |
| AuMg | B2, $a$ ≈ 3.26 Å [3] | +0.55 | +0.75 [1] |
| $BaAu_2$ | Hexagonal | +0.13 | +0.21 |

## 5. Valence-band photoemission spectra

Figure S4 shows the valence-band XPS spectra of $BaAu_2$ and elemental Au measured without charge neutralization. Although the two spectra exhibit distinct features in the Au 5*d*-band region, both exhibit a clear Fermi edge. To examine the possible influence of sample charging on the core-level binding energies, the spectra near the Fermi level were fitted using the following function (blue curves in Fig. S4 (b) and (d):

$$I(E_{bin}) = B + \frac{A + C(E_{bin} - E_0)}{2}\left[1 + \mathrm{erf}\left(\frac{E_{bin} - E_0}{\sqrt{2}\sigma}\right)\right]$$

Here, $I$ is the photoemission intensity, $E_{\mathrm{bin}}$ is the binding energy, $E_0$ is the Fermi edge position, and $\sigma$ characterizes the broadening of the Fermi edge. $A$, $B$, and $C$ represent the amplitude, constant background, and linear energy dependence of the photoemission intensity, respectively. The function erf denotes the error function. The $E_0$ values obtained by the fitting are −0.096 eV for $BaAu_2$ and −0.093 eV for and elemental Au. The nearly identical Fermi edge positions suggest that differential charging has a negligible effect on the observed Au 4*f* binding-energy shift of +0.21 eV.

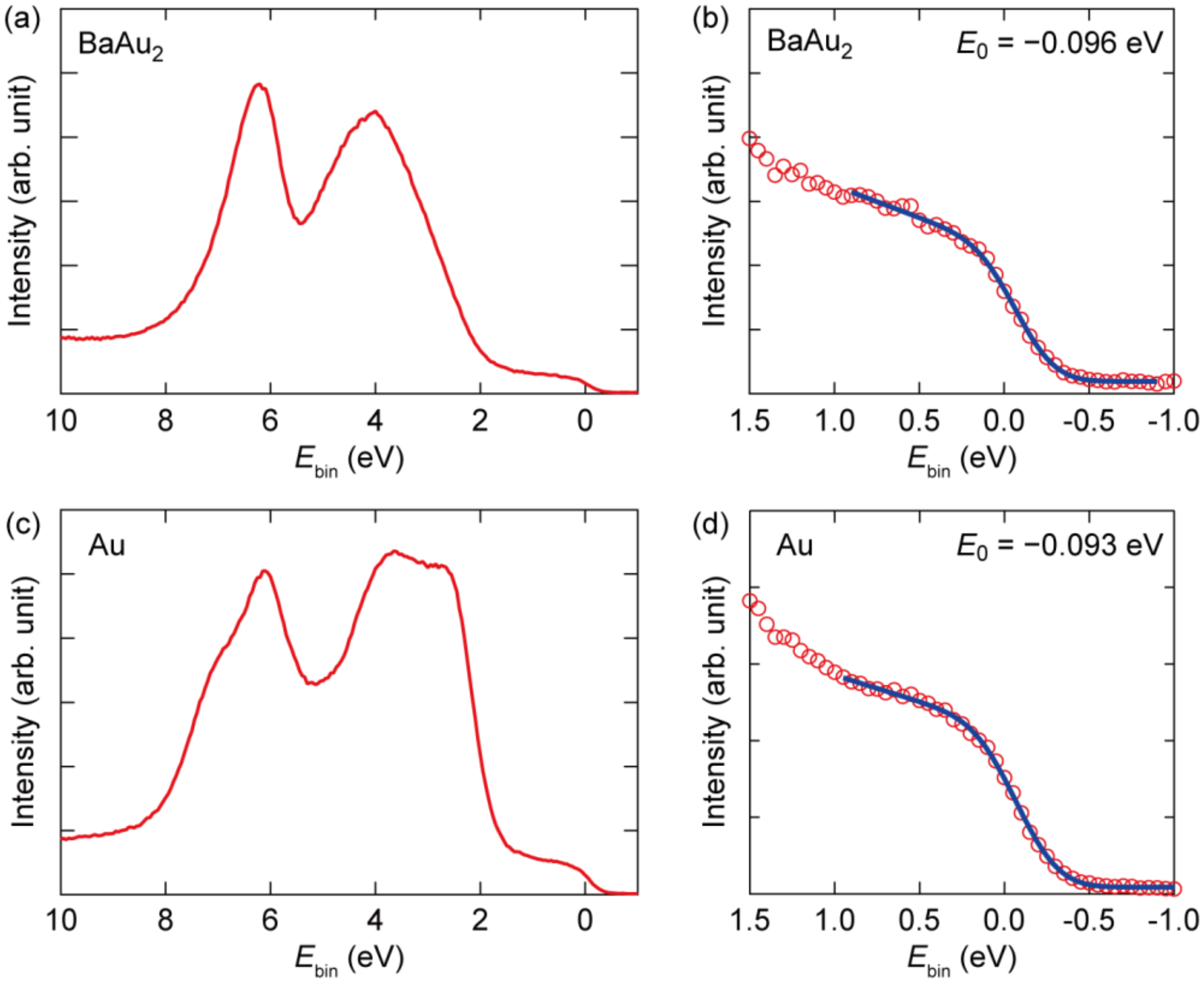

FIG. S4. Valence-band XPS spectra of $BaAu_2$ and elemental Au. (a) Valence-band spectrum of $BaAu_2$ and (b) its enlarged view near the Fermi level. (c) Valence-band spectrum of elemental Au and (d) its enlarged view near the Fermi level. In (b) and (d), open circles and solid blue curves represent experimental data and fits using an error-function-based model, respectively. The fitted Fermi edge positions $E_0$ are indicated in the respective panels. All spectra were measured using Al K$\alpha$ radiation without charge neutralization.

## 6. Air sensitivity of $BaAu_2$

$BaAu_2$ is sensitive to ambient air, particularly in finely powdered form. Figure S5 shows the powder XRD patterns of $BaAu_2$ before and after exposure to ambient air for 12 h. The characteristic reflections of $BaAu_2$ are strongly suppressed after 12-hour air exposure, accompanied by the emergence of reflections attributable to elemental fcc Au and $BaCO_3$.

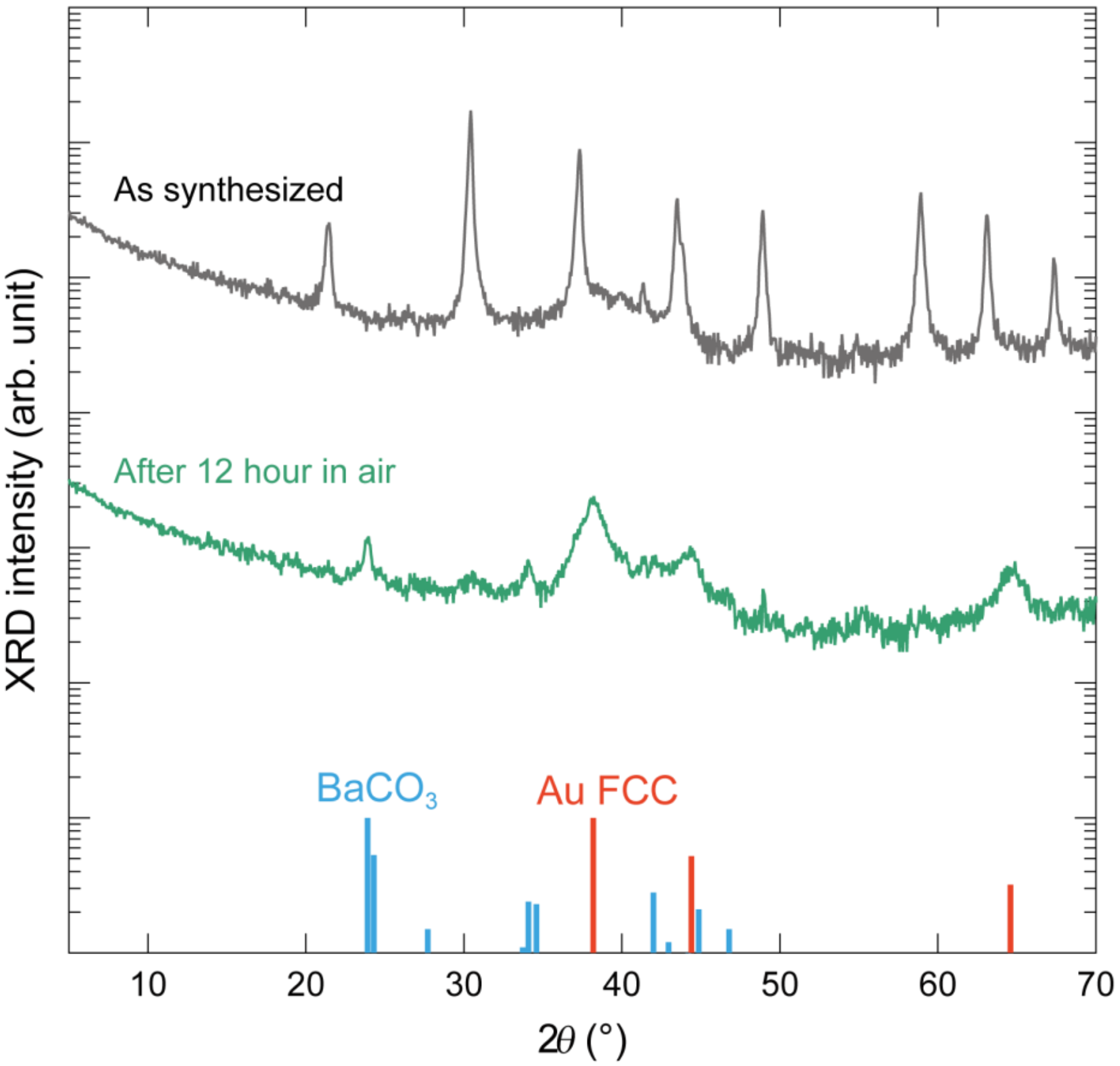

FIG. S5. X-ray diffraction patterns of $BaAu_2$ powder in the as-synthesized state and after exposure to ambient air for 12 h. The reference diffraction patterns of orthorhombic $BaCO_3$ (witherite, PDF #00-005-0378) and fcc Au (PDF #00-004-0784) are shown at the bottom. The disappearance of the $BaAu_2$ diffraction peaks and the emergence of peaks attributable to $BaCO_3$ and Au indicate the decomposition of $BaAu_2$ upon exposure to air.

To minimize surface degradation, the bulk sample was fractured immediately before XPS measurements and promptly introduced into the vacuum chamber. Nevertheless, the O 1*s* and C 1*s* spectra [Figs. S6(a) and S6(b)] exhibit peaks at approximately 531.9 and 290.1 eV, respectively. These peak positions are in close agreement with the reported binding energies for $BaCO_3$ (O 1*s*: 531.7 eV and C 1*s*: 289.9 eV) [9]. These observations suggest carbonate formation at the sample surface, consistent with the results of the air-exposure experiment. The additional C 1*s* peak at approximately 285.6 eV is likely associated with adventitious carbon.

Semiquantitative analysis of the XPS peak areas using relative sensitivity factors [10] yields an apparent atomic ratio of Ba : Au : C : O ≈ 1 : 0.68 : 0.41 : 1.58, where only the carbonate-related component of the C 1*s* spectrum (the peak around 290.1 eV) is included. The apparent O/C ratio of approximately 3.9 is reasonably close to the stoichiometric ratio of 3 for $BaCO_3$, considering the different probing depths and possible contributions from other oxygen-containing surface species. In contrast to the nearly stoichiometric Au/Ba ratio of $1.91 \pm 0.14$ obtained by EDX analysis (Fig. S2), the XPS results suggest substantial Ba enrichment near the sample surface, possibly associated with the formation of a $BaCO_3$-rich surface layer. Such a layer would attenuate the Au photoelectron signal from the underlying $BaAu_2$. The precise thickness and morphology of the degradation layer, however, cannot be determined from the present data.

Figures S6(c) and S6(e) show the Ba 3*d* photoelectron and Ba MNN Auger spectra, respectively. The modified Auger parameter, obtained by summing the Ba $3d_{5/2}$ binding energy (780.54 eV) and the Ba MNN Auger kinetic energy (596.65 eV), is approximately 1377.2 eV. This value is substantially smaller than that reported for elemental Ba (1381.6 eV) and comparable to those of ionic Ba compounds, such as BaO (1377.9 eV), $BaSO_4$ (1376.9 eV), $BaCO_3$ (1376.6 eV), and $BaF_2$ (1376.6 eV) [11,12]. Although this observation is consistent with the cationic character of Ba inferred from the Löwdin population analysis, the contribution of surface $BaCO_3$ prevents an unambiguous determination of the intrinsic Auger parameter of $BaAu_2$.

In contrast, $BaCO_3$ itself does not contribute to the Au 4*f* spectrum, although it can attenuate the photoelectron signal from the underlying $BaAu_2$. Moreover, the formation of bulk-like elemental Au would tend to reduce, rather than produce, the observed positive binding-energy shift. The valence-band spectrum also differs appreciably from that of elemental Au (Fig. S4). Although contributions from surface degradation cannot be entirely excluded, the positive Au 4*f* binding-energy shift and its agreement with the $Z + 1$ calculations for pristine $BaAu_2$ support the anionic character of Au inferred from the Löwdin population analysis, independently of the interpretation of the Ba Auger parameter.

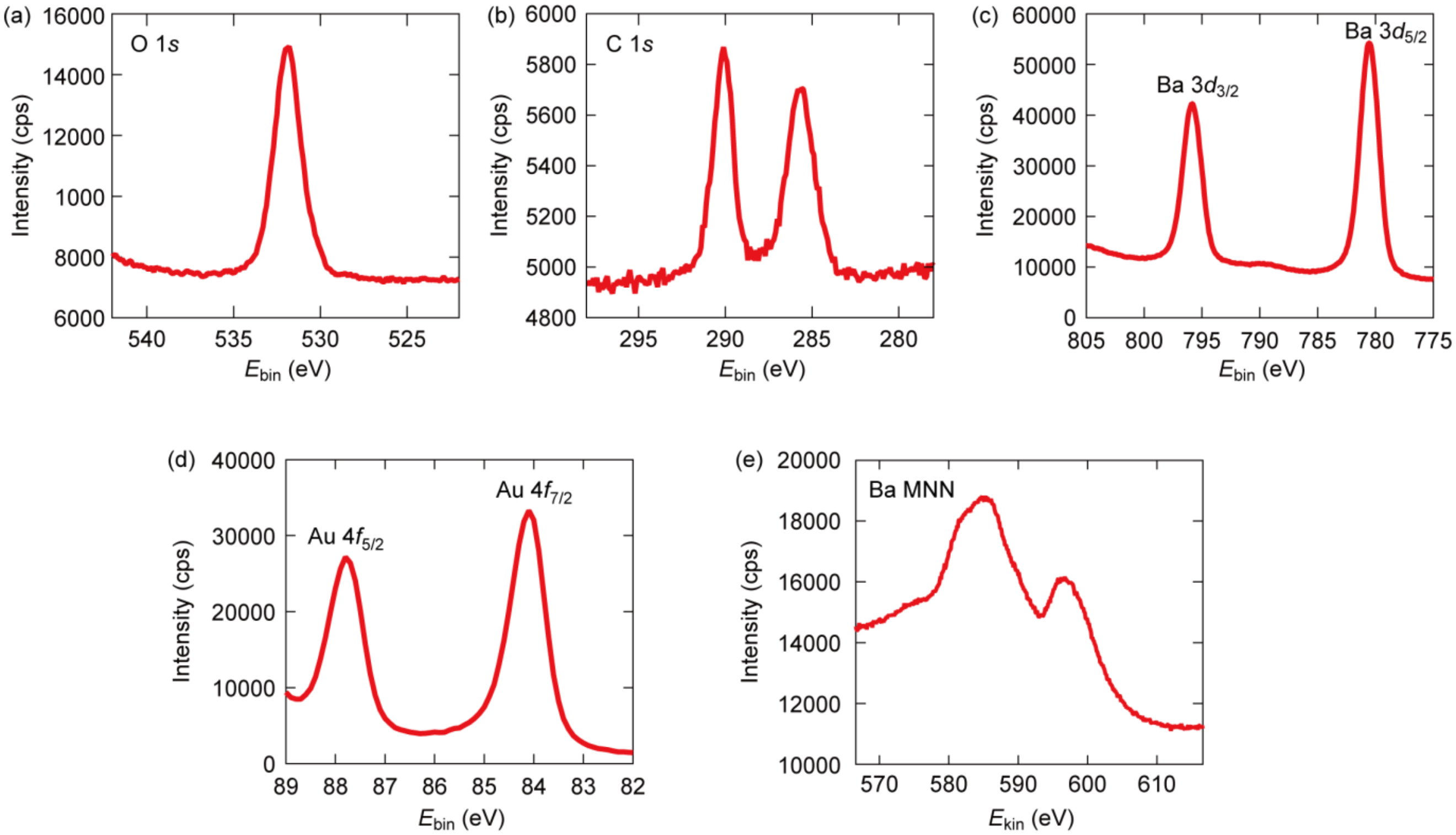

FIG. S6. (a) O 1*s*, (b) C 1*s*, (c) Ba 3*d*, and (d) Au 4*f* core-level photoelectron spectra and (e) Ba MNN Auger spectrum of $BaAu_2$ measured using Al K$\alpha$ radiation without charge neutralization.

For magnetotransport measurements, the FIB-fabricated specimens were transferred using a vacuum container and stored in a glovebox after electrical wiring. The cumulative exposure to ambient air after FIB fabrication, including loading into the measurement system, was estimated to be less than 10 min. A nanometer-scale surface degradation layer would have little effect on the conducting cross section, as all three dimensions of the specimens are several micrometers. Furthermore, the carrier densities extracted from the magnetotransport measurements are more than an order of magnitude smaller than the carrier density of elemental Au. The decomposition products are therefore unlikely to significantly affect the measured magnetotransport properties.

## 7. Soft-chemical treatment of $BaAu_2$

Soft-chemical treatments of $BaAu_2$ were performed in an attempt to selectively remove Ba and isolate the Au honeycomb layers. Approximately 1 g of $BaAu_2$ was ground into a powder using an agate mortar in an Ar-filled glovebox. The powder was divided into five portions of approximately 0.2 g each and subjected to chemical treatments with $Br_2$, $I_2$, $CH_3CN$, HCl, and $H_2O$ in separate 50 mL Erlenmeyer flasks.

For the $I_2$ treatment, 16.23 mL of $CH_3CN$ and 3.77 mL of a 0.5 M $I_2$ solution in $CH_3CN$ were added to the $BaAu_2$ powder, yielding a total solution volume of 20 mL and an $I_2$ concentration of approximately 0.094 M. The amount of $I_2$ corresponded to five molar equivalents relative to $BaAu_2$. As a control experiment, the $BaAu_2$ powder was immersed in 20 mL of pure $CH_3CN$. Both treatments were conducted for 5 days.

For the HCl treatment, the $BaAu_2$ powder was immersed in 20 mL of a 0.1 M aqueous HCl solution for 3 days, with the solution replaced every 24 h. As a control experiment, the $BaAu_2$ powder was immersed in 20 mL of pure water for 3 days. These aqueous treatments were performed in ambient air.

After the chemical treatments, the solid products were collected by filtration, washed with the corresponding solvent ($CH_3CN$ or $H_2O$), and subsequently characterized by XRD and SEM.

Figure S7 shows the XRD patterns of $BaAu_2$ after treatment with $Br_2$, $I_2$, $CH_3CN$, HCl, and $H_2O$. Figure S8 shows SEM images and corresponding EDX spectra of the $Br_2$-, $I_2$-, and HCl-treated samples. The $Br_2$-treated sample exhibits spatially distinct Ba-rich and Au-rich regions, with the latter shown in Fig. S8(a).

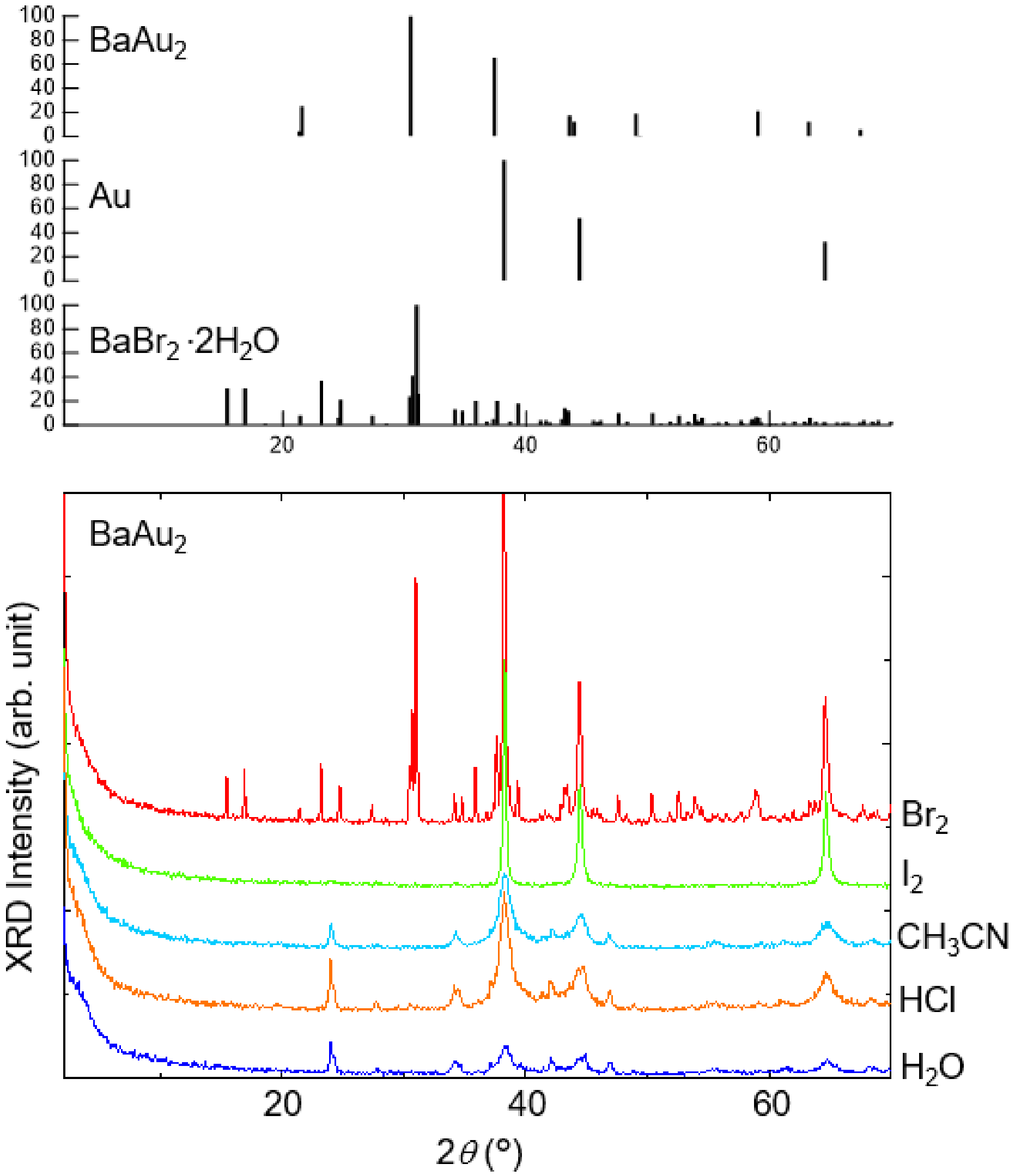

FIG. S7. X-ray diffraction (XRD) patterns of $BaAu_2$ after chemical treatment with $Br_2$, $I_2$, $CH_3CN$, HCl, and $H_2O$ (lower panel). Reference diffraction patterns of $BaAu_2$ (PDF #01-078-7997) and elemental Au (PDF #00-004-0784), and $BaBr_2 \cdot 2H_2O$ (PDF #01-073-5986) are shown in the upper panels for comparison. The experimental patterns are vertically offset for clarity.

The Au-rich regions of the $Br_2$-treated sample and the observed regions of the $I_2$-treated sample exhibit porous morphologies with weak Ba signals in the EDX spectra. In contrast, the HCl-treated sample retains a layered morphology with appreciable Ba signals. The XRD pattern of the $Br_2$-treated sample can be accounted for by reflections of $BaBr_2$ and elemental fcc Au, whereas that of the $I_2$-treated sample is dominated by reflections of elemental fcc Au. No clear diffraction evidence for an increase in the spacing between the Au honeycomb layers was obtained, as would be indicated by shifts of the $00l$ reflections toward lower diffraction angles ($2\theta \approx 21.6°$, $43.9°$, and $68.3°$ for $l = 1, 2,$ and $3$, respectively, in pristine $BaAu_2$). None of these treatments provided clear evidence for the isolation of crystalline Au honeycomb layers. These observations suggest that the Ba layers play an important role in stabilizing the Au honeycomb network.

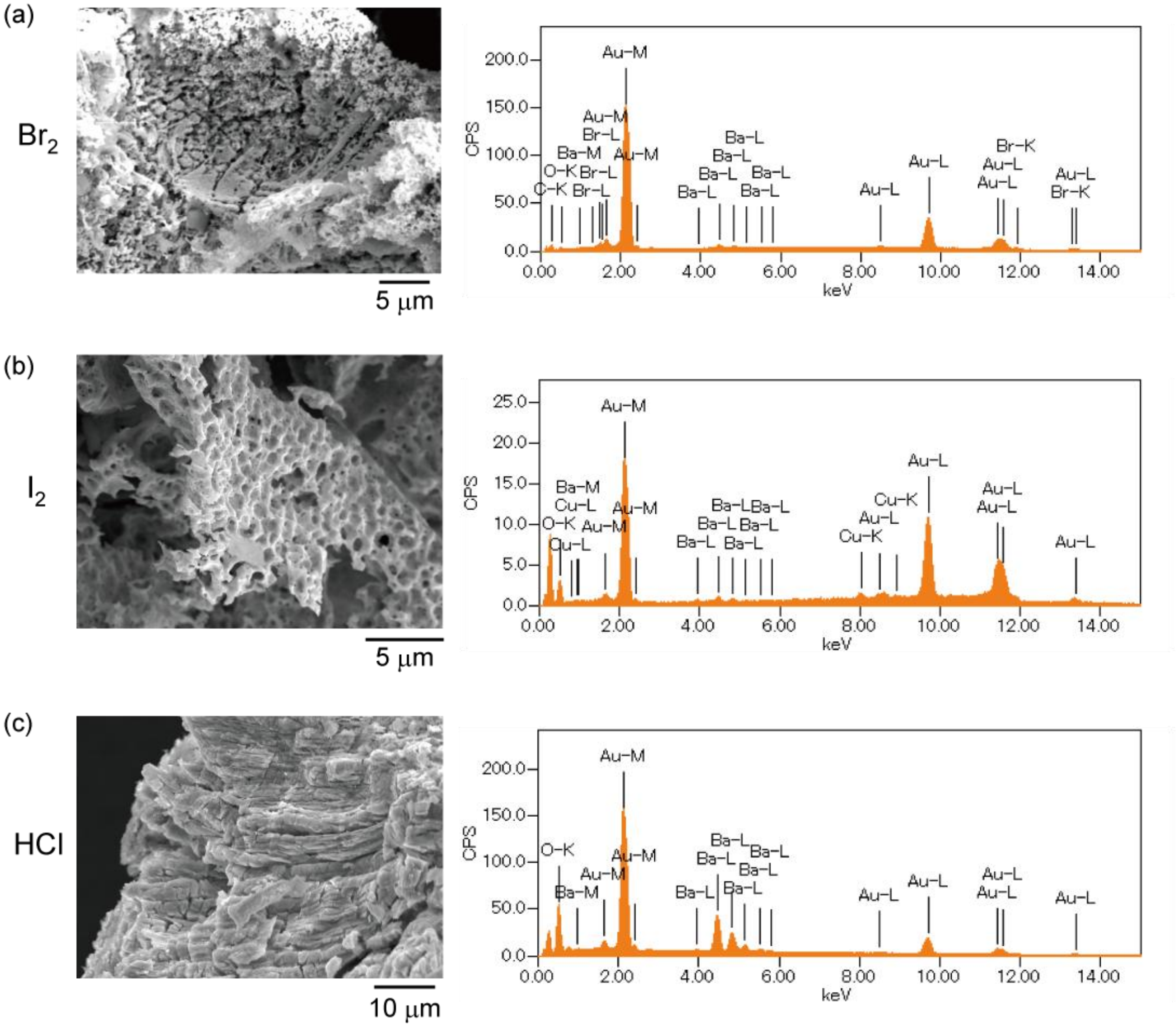

FIG. S8. Scanning electron microscopy (SEM) images (left) and corresponding energy-dispersive x-ray spectroscopy (EDX) spectra (right) of $BaAu_2$ after chemical treatment with (a) $Br_2$, (b) $I_2$, and (c) HCl.

## 8. Orbital contributions to the electronic structure of $BaAu_2$

Figures S9 and S10 show the orbital-projected band structures of $BaAu_2$ calculated without and with SOC, respectively. The Au 5*d* states are predominantly located well below the Fermi level, whereas the bands near the Fermi level are dominated by Au 6*p* character, with smaller contributions from Au 6*s* and Ba-derived states. This characteristic orbital distribution is largely preserved upon inclusion of SOC, despite the substantial modifications of the band dispersions near the crossings discussed in the main text. These results support the description of the electronic structure near the Fermi level in terms of the Au 6*p*-orbital honeycomb network.

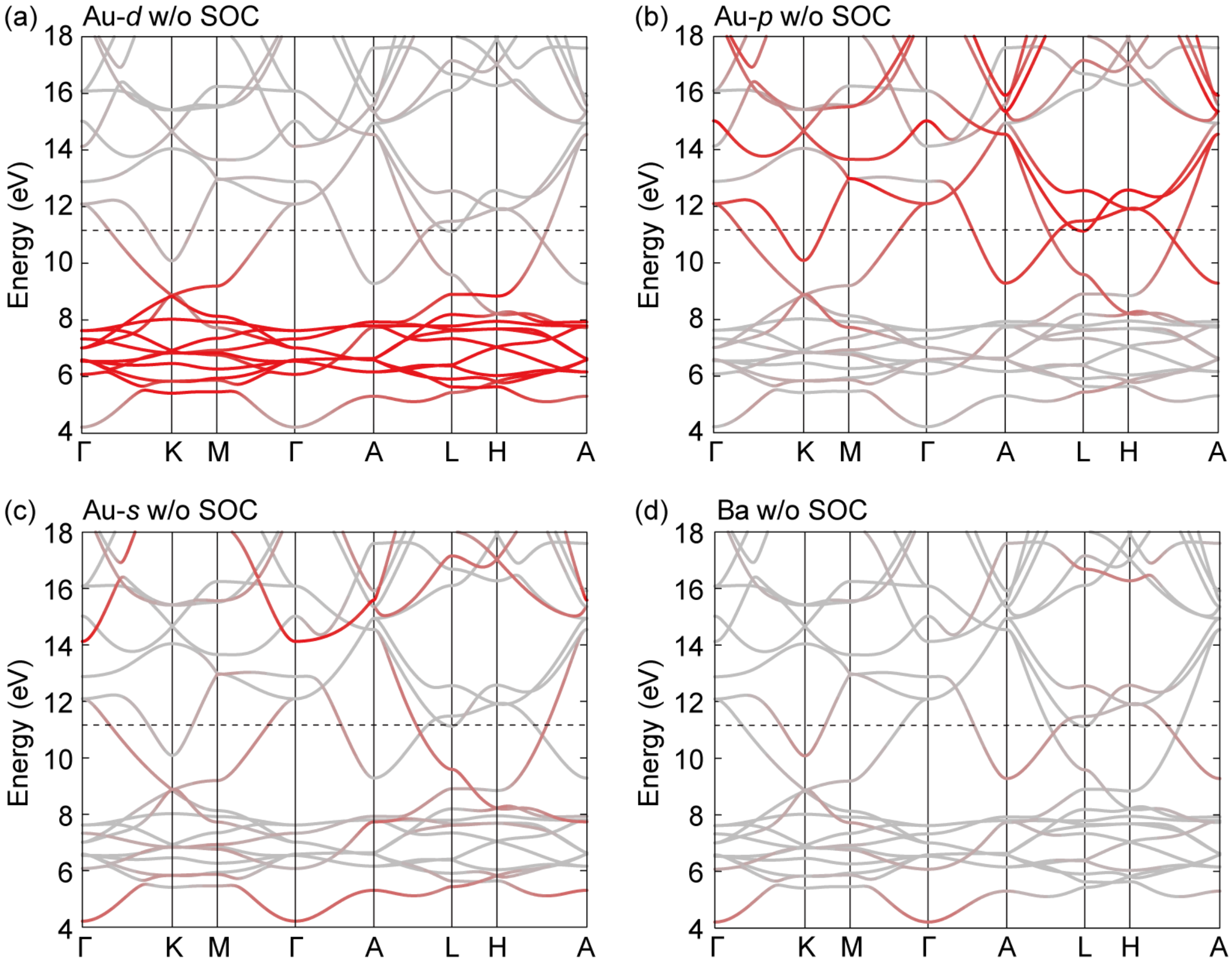

FIG. S9. Orbital-projected band structures of $BaAu_2$ calculated without spin–orbit coupling. The gradual red color indicates the orbital contribution from (a) Au 5*d*, (b) Au 6*p*, (c) Au 6*s*, and (d) Ba-derived states. The horizontal dashed line denotes the Fermi level.

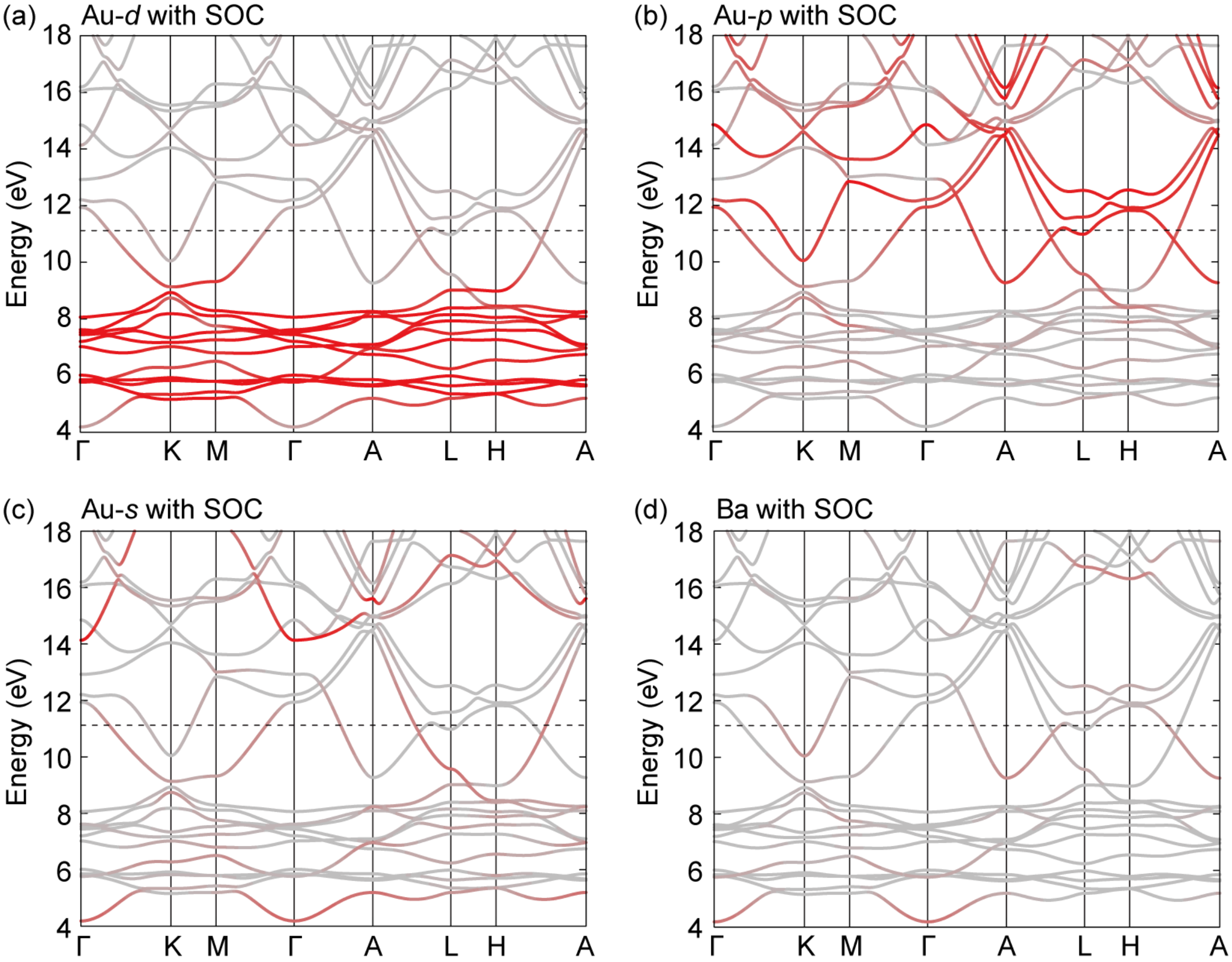

FIG. S10. Orbital-projected band structures of $BaAu_2$ calculated with spin–orbit coupling. The gradual red color indicates the orbital contribution from (a) Au 5*d*, (b) Au 6*p*, (c) Au 6*s*, and (d) Ba-derived states. The horizontal dashed line denotes the Fermi level.

## 9. Micropatterned $BaAu_2$ sample by focused ion beam technique

The transport properties were measured using the contact geometry shown in Fig. S11. Here, $I_{ij}$ denotes a dc current applied from contact $i$ to contact $j$, and $V_{ij}$ denotes the voltage $V_i - V_j$. The longitudinal resistance for $I \perp a$ axis was measured using $I_{36}$ = 2 mA and $V_{45}$. The Hall resistance was measured using $I_{14}$ = 2 mA and the transverse voltage $V_{36}$.

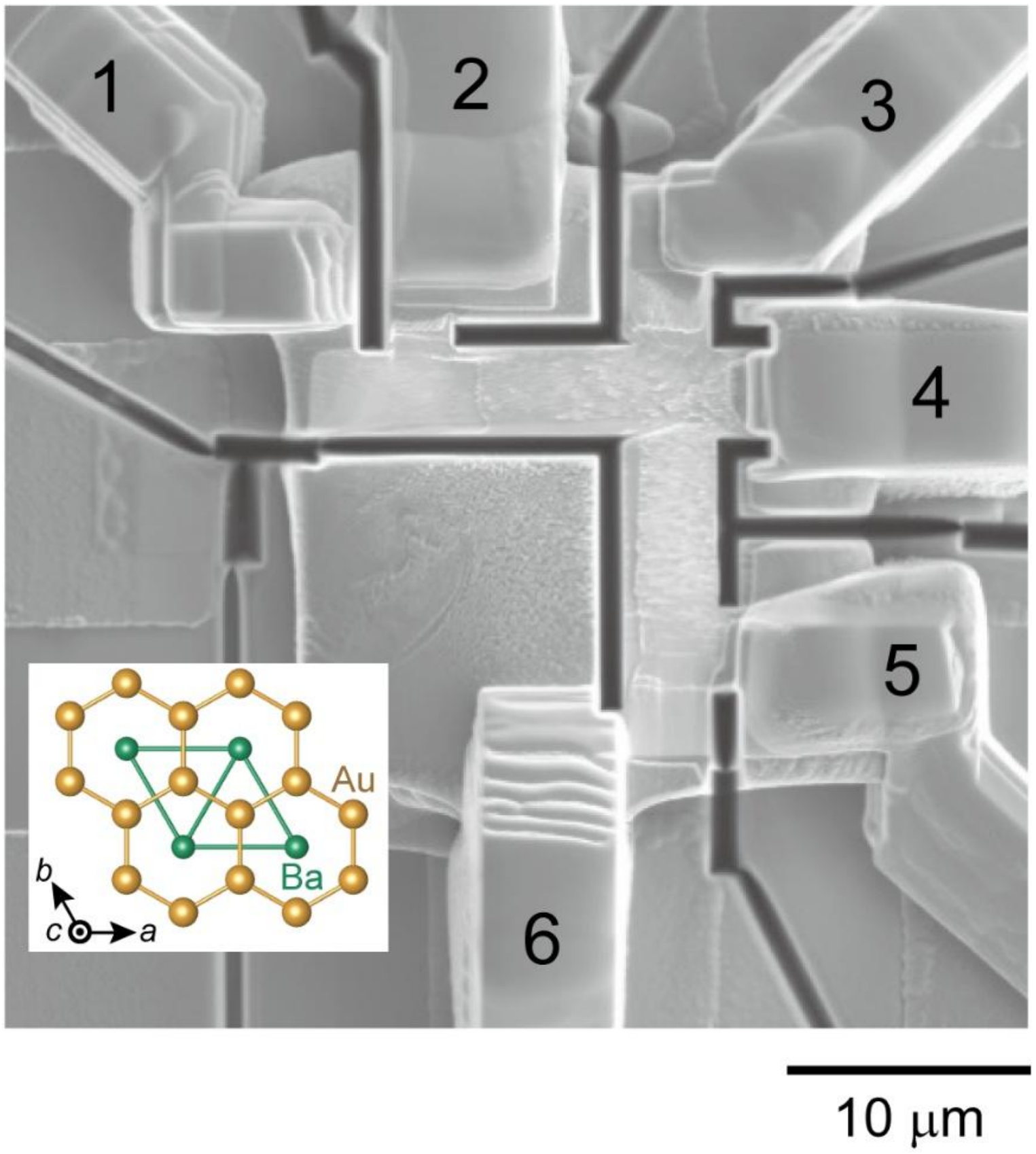

FIG. S11. Scanning electron microscopy image of the focused-ion-beam-fabricated $BaAu_2$ transport sample mounted on silicon substrate. The Pt electrical contacts are labeled by numbers. The inset shows the crystallographic orientation determined by electron backscatter diffraction pattern (EBSD), together with the $BaAu_2$ crystal structure viewed along the $c$ axis.

## 10. EBSD characterization and crystallographic alignment of $BaAu_2$

The EBSD characterization of the extracted $BaAu_2$ crystal is summarized in Fig. S12. The crystallographic orientation was first determined by EBSD measurements on the side surface [Fig. S12(f)]. Based on this orientation, the crystal was machined by FIB to expose the (0001) plane [Fig. S12(a)]. Subsequent EBSD measurements confirmed the near-(0001) orientation of the exposed surface and determined the in-plane crystallographic orientation [Figs. S12(b)–S12(e)]. Magnetotransport devices (Fig. S11) were then fabricated along the desired crystallographic directions, avoiding the orange circular region of different orientation in Fig. S12(e).

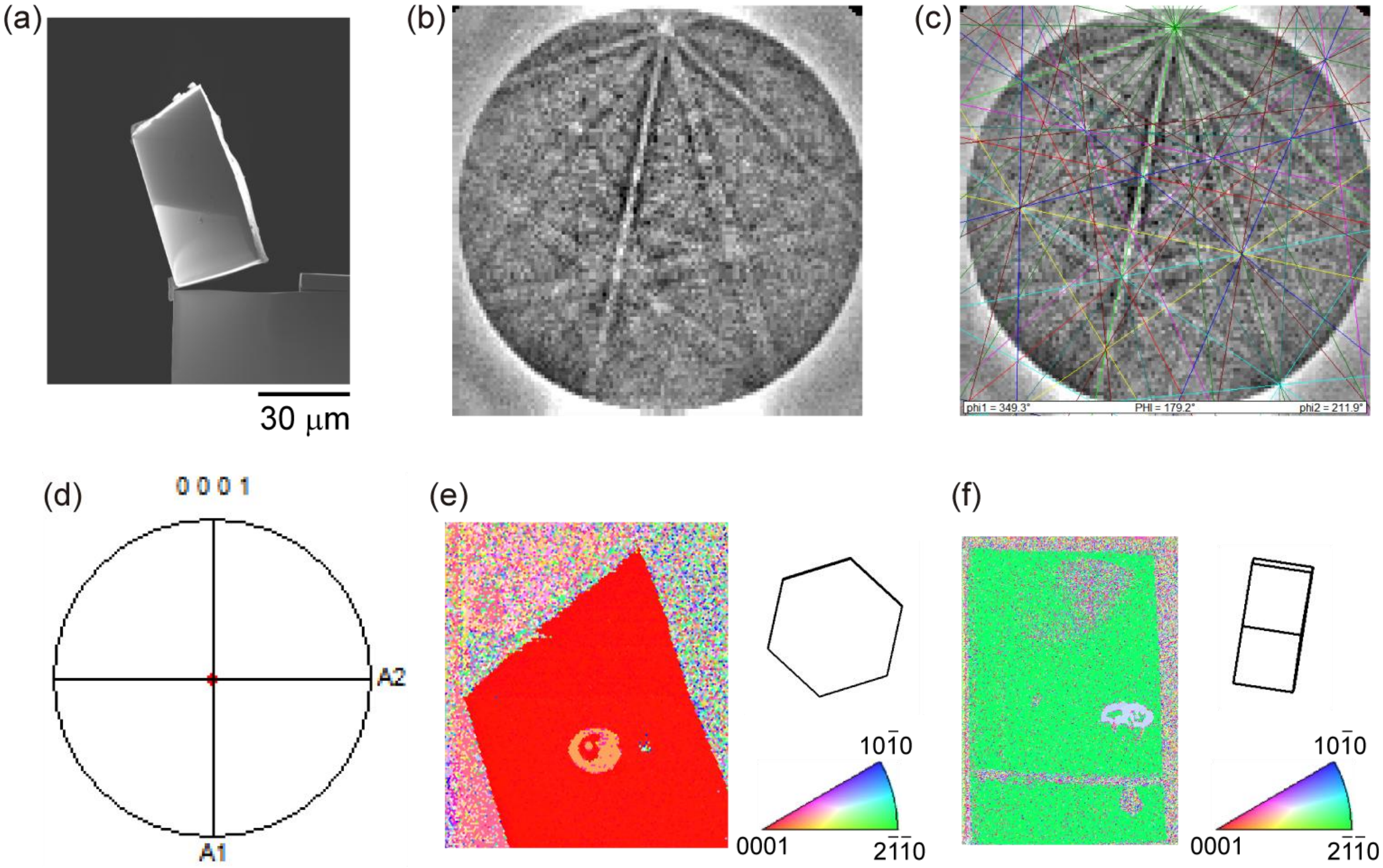

FIG. S12. EBSD characterization of a crystalline domain extracted from arc-melted $BaAu_2$. (a) SEM image of the crystal after FIB machining to expose the (0001) plane. (b) Experimental EBSD pattern showing clear Kikuchi patterns and (c) its indexing result. (d) (0001) pole figure. (e) EBSD orientation map of the exposed (0001) surface. (f) EBSD orientation map of the side surface acquired prior to the orientation-guided FIB machining. The color legends in (e) and (f) indicate the crystallographic orientations. The corresponding crystal orientations determined by EBSD are schematically illustrated alongside the maps.

## 11. Temperature dependence of resistivity

Figure S13 shows the temperature dependence of the zero-field longitudinal resistivity of $BaAu_2$ for current flowing perpendicular to the *a* axis within the basal plane. The resistivity decreases monotonically with decreasing temperature, indicating metallic behavior. The residual resistivity ratio, $\rho_{xx}(300\ \mathrm{K})/\rho_{xx}(2.4\ \mathrm{K})$, is approximately 22.

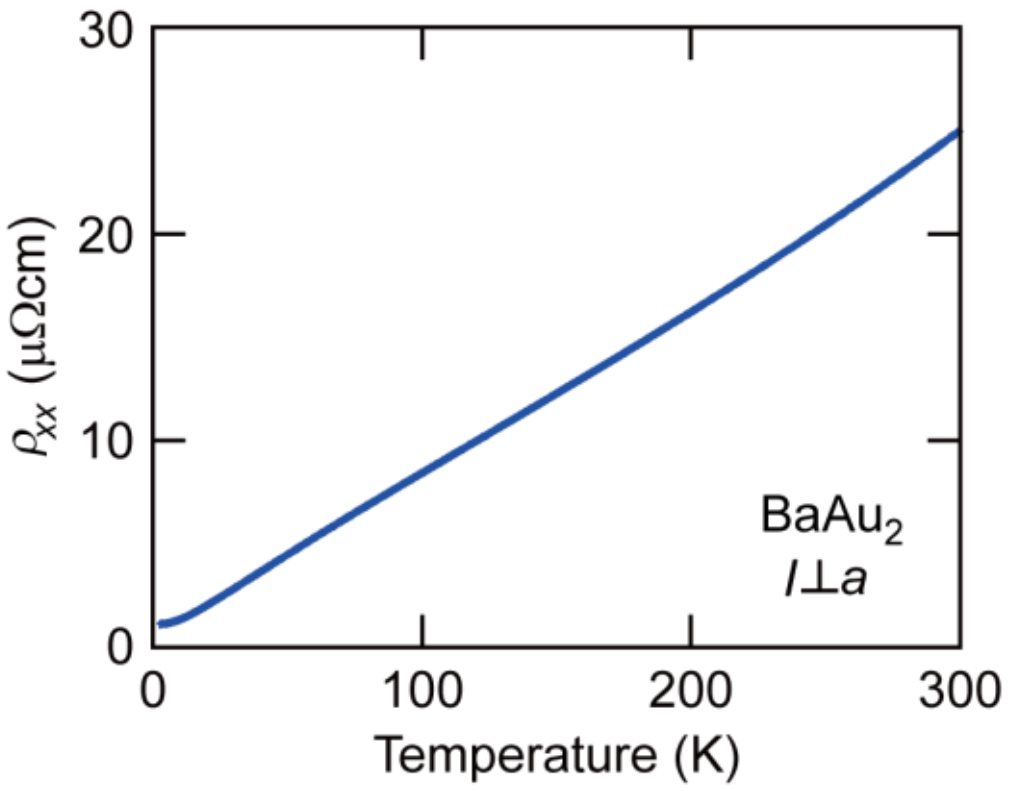

FIG. S13. Temperature dependence of the zero-field longitudinal resistivity, $\rho_{xx}$, of $BaAu_2$ for current flowing perpendicular to the *a* axis within the basal plane.

## 12. Two-carrier analysis of magnetotransport data

To reduce statistical noise, both the Hall resistance $\rho_{yx}(B)$ and the longitudinal resistivity $\rho_{xy}(B)$ were averaged over neighboring data points. The processed datasets were then resampled onto a common magnetic-field grid by interpolation, ensuring consistent field points for the simultaneous two-carrier fitting.

### Two-carrier transport model

The magnetotransport was analyzed using a conventional two-carrier model describing the conductivity tensor

$$\sigma_{xx}(B) = \frac{ne\mu_e}{1 + (\mu_e B)^2} + \frac{pe\mu_h}{1 + (\mu_h B)^2}$$

$$\sigma_{xy}(B) = \frac{ne\mu_e^2 B}{1 + (\mu_e B)^2} - \frac{pe\mu_h^2 B}{1 + (\mu_h B)^2}$$

where $n$ and $p$ are the electron and hole carrier densities and $\mu_e$ and $\mu_h$ are their respective mobilities. The resistivity tensor was obtained from the inverse conductivity tensor.

The Hall resistivity $\rho_{yx}(B)$ and longitudinal resistivity $\rho_{xx}(B)$ were fitted simultaneously using a nonlinear least-squares procedure. Equal weights were assigned to the Hall and longitudinal components during the fitting.

Because the two-carrier model may exhibit multiple local minima in parameter space, the fitting was performed using a multi-start optimization procedure. A multi-start optimization was performed using 81 initial parameter around the central estimates:

$$n = 1 \times 10^{21} \text{ cm}^{-3}$$

$$p = 1 \times 10^{21} \text{ cm}^{-3}$$

$$\mu_e = 800 \text{ cm}^2/\text{Vs}$$

$$\mu_h = 800 \text{ cm}^2/\text{Vs}$$

in which the initial carrier densities $n$, $p$ were generated over approximately $2 \times 10^{20}$–$5 \times 10^{21}$ $\text{cm}^{-3}$, and the initial mobilities $\mu_e$, $\mu_h$ over approximately 113–5660 $\text{cm}^2/\text{Vs}$ by applying logarithmic offsets to the central values. This broad parameter range covers typical carrier densities and mobilities reported for semimetallic systems and prevents the optimization from converging to spurious local minima. Each initial condition was subsequently refined using nonlinear least-squares optimization. During subsequent local refinement, the parameters were constrained within broad bounds of $10^{18}$–$10^{23}$ $\text{cm}^{-3}$ for $n$, $p$ and 0.1–$10^5$ $\text{cm}^2/\text{Vs}$ for $\mu_e$, $\mu_h$. All fitting solutions were ranked according to their mean squared fitting error. The 20 best solutions were retained for further analysis. The resulting parameter values are summarized in **Table S2**.

**Table S2.** The 20 best solutions from the two-carrier model fitting. The two-carrier fitting was repeated using different initial guesses for the carrier densities and mobilities. The 20 best solutions are ranked according to the mean squared error (MSE). The table lists the optimized fitting parameters obtained for each initial parameter set.

| | Parameters obtained by fitting | | | | Initial parameters | | | | |
|---|---|---|---|---|---|---|---|---|---|
| Ranking | $n$ ($10^{20}$ $cm^{-3}$) | $p$ ($10^{20}$ $cm^{-3}$) | $\mu_e$ ($10^2$ $cm^2/Vs$) | $\mu_h$ ($10^2$ $cm^2/Vs$) | $n_0$ ($10^{20}$ $cm^{-3}$) | $p_0$ ($10^{20}$ $cm^{-3}$) | $\mu_{e0}$ ($10^2$ $cm^2/Vs$) | $\mu_{h0}$ ($10^2$ $cm^2/Vs$) | MSE $\times 10^3$ |
| 1 | 30.1 | 17.3 | 12.4 | 9.56 | 50.1 | 50.1 | 8.0 | 8.0 | 2.930 |
| 2 | 30.1 | 17.3 | 12.4 | 9.59 | 2.0 | 2.0 | 8.0 | 8.0 | 2.930 |
| 3 | 30 | 17.4 | 12.4 | 9.46 | 50.1 | 2.0 | 8.0 | 1.13 | 2.931 |
| 4 | 30.2 | 17.2 | 12.4 | 9.62 | 2.0 | 2.0 | 8.0 | 56.6 | 2.931 |
| 5 | 30.2 | 17.2 | 12.4 | 9.64 | 2.0 | 2.0 | 1.13 | 8.0 | 2.932 |
| 6 | 30.2 | 17.2 | 12.4 | 9.64 | 10.0 | 10.0 | 1.13 | 56.6 | 2.932 |
| 7 | 30.2 | 17.2 | 12.4 | 9.64 | 10.0 | 10.0 | 56.6 | 56.6 | 2.932 |
| 8 | 29.9 | 17.5 | 12.5 | 9.43 | 50.1 | 10.0 | 56.6 | 8.0 | 2.933 |
| 9 | 30.2 | 17.1 | 12.4 | 9.66 | 2.0 | 2.0 | 1.13 | 56.6 | 2.933 |
| 10 | 30.2 | 17.1 | 12.4 | 9.65 | 50.1 | 2.0 | 56.6 | 1.13 | 2.933 |
| 11 | 30.3 | 17.1 | 12.4 | 9.68 | 50.1 | 10.0 | 8.0 | 8.0 | 2.934 |
| 12 | 30.3 | 17.1 | 12.4 | 9.68 | 2.0 | 2.0 | 56.6 | 1.13 | 2.935 |
| 13 | 30.0 | 17.5 | 12.5 | 9.39 | 2.0 | 2.0 | 56.6 | 8.0 | 2.935 |
| 14 | 30.3 | 17.1 | 12.3 | 9.68 | 10.0 | 2.0 | 56.6 | 8.0 | 2.935 |
| 15 | 30.3 | 17.0 | 12.3 | 9.70 | 2.0 | 10.0 | 1.13 | 56.6 | 2.937 |
| 16 | 30.3 | 17.1 | 12.4 | 9.73 | 2.0 | 2.0 | 1.13 | 1.13 | 2.937 |
| 17 | 30.4 | 17.0 | 12.3 | 9.70 | 2.0 | 2.0 | 8.0 | 1.13 | 2.939 |
| 18 | 29.8 | 17.6 | 12.5 | 9.29 | 10.0 | 50.1 | 8.0 | 8.0 | 2.943 |
| 19 | 30.4 | 17.0 | 12.3 | 9.82 | 10.0 | 2.0 | 56.6 | 1.13 | 2.948 |
| 20 | 30.5 | 16.9 | 12.3 | 9.85 | 50.1 | 2.0 | 56.6 | 8.0 | 2.951 |

## Robustness of the carrier densities obtained from the two-carrier fitting

Figure S14 shows the electron density $n$ and hole density $p$ obtained from the 20 best fitting solutions with the smallest mean squared fitting error. This means that the carrier density values are insensitive to the initial parameters used for the fitting. This confirms that the conclusion of nearly compensated electron–hole transport, with a slightly higher electron density than hole density, is robust within the two-carrier approximation.

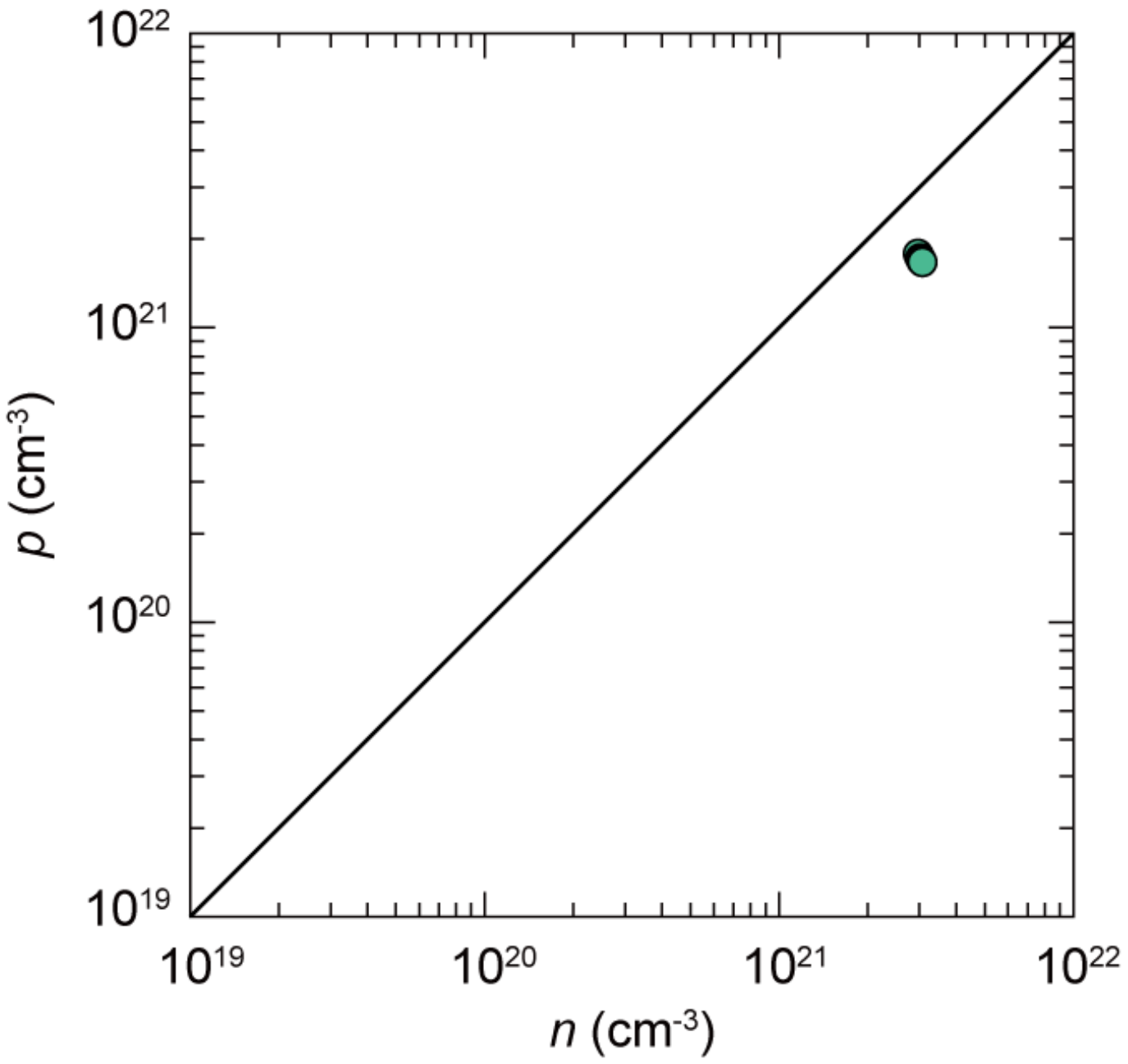

FIG. S14. Robustness of the carrier densities obtained from the two-carrier fitting. Electron density $n$ and hole density $p$ obtained from the 20 best fitting solutions with different initial parameters. The solid line indicates $n = p$. The solutions are clustered near the compensation line, with $n$ slightly larger than $p$, indicating nearly compensated electron–hole transport.

# Reference

[1] G. K. Wertheim, R. L. Cohen, G. Crecelius, K. W. West, and J. H. Wernick, Phys. Rev. B **20**, 860 (1979).

[2] H. Ipser, A. Mikula, and P. Terzieff, Monatsh. Chem. **114**, 1177 (1983).

[3] Y. M. S. M. K. Katada, Trans. Jpn. Inst. Met. **22**, 367 (1981).

[4] P. Giannozzi *et al.*, J. Phys.: Condens. Matter **21**, 395502 (2009).

[5] P. Giannozzi *et al.*, J. Phys.: Condens. Matter **29**, 465901 (2017).

[6] W. F. Harms, Albert-Ludwigs-Universität Freiburg, 2008.

[7] J. P. Perdew, K. Burke, and M. Ernzerhof, Phys. Rev. Lett. **77**, 3865 (1996).

[8] A. Dal Corso, Computational Materials Science **95**, 337 (2014).

[9] O. Karslıoğlu, L. Trotochaud, I. Zegkinoglou, and H. Bluhm, J. Electron. Spectrosc. Relat. Phenom. **225**, 55 (2018).

[10] J. F. M. W. F. S. P. E. S. K. D. Bomben, *Handbook of X-ray Photoelectron Spectroscopy* (Physical Electronics, Inc., 1995), Vol. Eden Prairie, Minnesota, United States of America.

[11] C. D. Wagner, *The NIST X-Ray Photoelectron Spectroscopy (XPS) Database, NIST Technical Note 1289* 1991).

[12] M. Satta and G. Moretti, J. Electron. Spectrosc. Relat. Phenom. **178-179**, 123 (2010).